\documentclass[aps,pra,twocolumn,10pt,longbibliography]{revtex4-1}
\usepackage{amsmath}
\usepackage{amsfonts}
\usepackage{amssymb}{\tiny }
\usepackage{mathtools}
\usepackage{booktabs} 
\usepackage{times}
\usepackage{bm}
\usepackage{cases}
\usepackage[version=4]{mhchem}
\usepackage{graphicx}
\usepackage[caption=false]{subfig}
\usepackage[usenames]{color}
\usepackage[bookmarks=true,colorlinks,linkcolor=blue, urlcolor=blue,citecolor=blue]{hyperref}

\definecolor{darkred}{rgb}{0.847059, 0.141176, 0.164706}
\definecolor{darkgreen}{rgb}{0,0.4,0}
\definecolor{darkblue}{rgb}{0.254902, 0.411765, 0.882353}

\allowdisplaybreaks%

\begin{document}
\title{Yu-Shiba-Rusinov states in flat-band superconductors with tunable quantum geometry}
\author{Yong-Hao Gao$^{1}$}
\author{Xin Liu$^{1,2,3,4}$}
\email{phyliuxin@sjtu.edu.cn}
\affiliation{$^{1}$Tsung-Dao Lee Institute, Shanghai Jiao Tong University, Shanghai 200240, China}
\affiliation{$^{2}$School of Physics and Wuhan National High Magnetic Field Center, Huazhong University of Science and Technology, Wuhan, Hubei 430074, China}
\affiliation{$^{3}$Hefei National Laboratory, Hefei 230088, China}
\affiliation{$^{4}$Shanghai Research Center for Quantum Sciences, Shanghai 201315, China}

\date{\today}

\begin{abstract}
	We investigate how flat-band Bloch wave functions enter the	many-body Yu-Shiba-Rusinov (YSR) spectrum and its spatially	resolved tunneling weights for a quantum spin-$1/2$ Anderson	impurity in a superconductor. A superconducting Schrieffer-Wolff transformation followed by projection onto an isolated flat band yields a single impurity-coupled bath orbital with antiferromagnetic exchange, potential scattering, and anomalous scattering. Exact diagonalization of the resulting effective Hamiltonian determines the singlet-doublet transition and the single-electron excitation spectrum.	The excitation energies depend on the norm of the projected
	hybridization, whereas the local YSR pole residues factorize into many-body transition weights and the spatial probability density of the active orbital. Consequently, the two bias polarities share the same normalized	spatial profile despite having different integrated weights. The quadratic spread of this profile contains a hybridization-weighted quantum-metric contribution, an amplitude-gradient term, and a covariance involving the hybridization phase and Berry connection. For a dimerized Lieb lattice, orbital interference changes both the spatial extent and the singlet-doublet boundary at fixed bare hybridization strength. Conversely, distinct spatial profiles can coexist with identical excitation energies at fixed projected coupling. These results distinguish the geometric information carried by YSR spectral weights from the orbital overlap controlling the many-body energy spectrum.
\end{abstract}

\maketitle


\section{Introduction}
\label{sec:introduction}

Magnetic impurities in spin-singlet superconductors generate Yu-Shiba-Rusinov (YSR) excitations that provide a local probe of the interplay between magnetism and superconducting pairing~\cite{Yu1965,Shiba1968,Rusinov1969,Balatsky2006}. For a quantum impurity, these excitations connect many-body states of opposite fermion parity~\cite{PhysRevB.55.12648,PhysRevLett.26.428,PhysRevB.91.045441,PhysRevB.81.014524,Oguri2004,Bauer2007,PhysRevB.93.024523,PhysRevLett.125.256805,Heinrich2018,PhysRevB.103.205424,PhysRevB.87.075125,PhysRevLett.121.196803,PhysRevLett.115.087001,Hatter2015,Franke2011332,PhysRevLett.128.247001,Mnard2015,PhysRevLett.127.186804,j7b4-ywmp}. Their energies and tunneling weights reflect the competition between an impurity-bath singlet and a spin-doublet ground state. A zero-energy crossing marks a change of ground-state parity, whereas spatially resolved YSR spectroscopy reveals how the associated transition weight is distributed through the superconducting bath. Understanding both aspects requires a description that retains the quantum dynamics of the impurity together with the orbital structure of the bath.

In recent years, the study of flat-band systems has attracted much attention due to the discovery of superconducting moiré materials with nearly flat bands~\cite{Cao2018a,Cao2018b,PhysRevResearch.7.023273,Checkelsky2024,PhysRevLett.132.036501,zdyq-3m9x,tgtq-nrrt,Rhim2020,Rhim2021,PhysRevB.111.035134,n9xt-973b,Ying2026,Huhtinen2022,PhysRevLett.132.026002}. In particular, flat-band superconductors provide a setting in which the spatial structure of the YSR spectral weight cannot be inferred from the band dispersion alone due to the vanishing Fermi velocity $v_F$ and bandwidth $D$. The conventional criterion $\Delta/T_K\approx 1.1$~\cite{PhysRevLett.127.186804,j7b4-ywmp} for the singlet-doublet transition is also ill-defined as the Kondo temperature $T_K \sim D \mathrm{exp}(-{1}/{\rho J})\sim 0$ in the flat-band limit. Here, $\Delta, J$ and $\rho$ are the superconducting gap, exchange coupling, and density of states at the Fermi level, respectively. For the flat-band superconductor, although the intraband group velocity vanishes in an exactly flat band, its Bloch eigenvectors can retain nontrivial momentum dependence. The quantum metric associated with these eigenvectors contributes to the superfluid weight and other properties of flat-band superconductivity~\cite{PeottaTorma2015,PhysRevLett.117.045303,PhysRevB.95.024515, Huhtinen2022,PhysRevLett.132.026002}. A local impurity also samples this structure: projection of a localized hybridization impurity onto a flat band generally produces an extended orbital whose shape depends on both the band projector and the impurity coupling pattern. Consequently, identical flat-band dispersions need not produce identical impurity spectra or spatial tunneling profiles.

\begin{figure}[t]
	\centering
	\includegraphics[width=8.6cm]{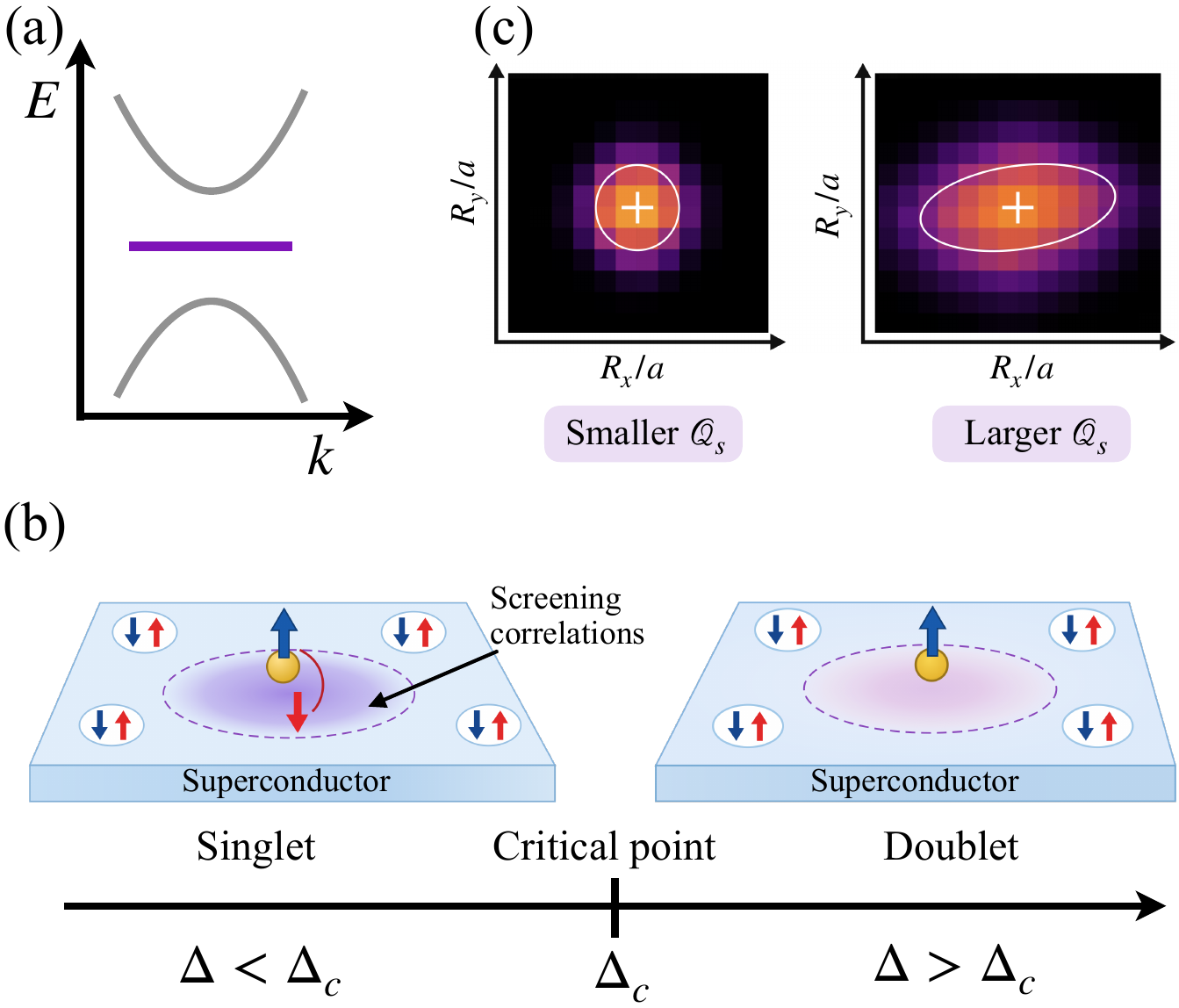}
	\caption{Schematic overview of quantum-impurity physics in a flat-band superconductor. (a) An isolated flat band separated from dispersive bands. 	(b) Competition between impurity screening and superconducting pairing: increasing the superconducting gap $\Delta$ across $\Delta_c$ drives a transition from an impurity-bath singlet to an unscreened spin doublet. Paired arrows represent the superconducting background, while the shaded region indicates the impurity-coupled active bath orbital. (c) YSR spectral-weight profiles with different quadratic spreads $\mathcal Q_s$, illustrating how Bloch-state geometry and the impurity hybridization profile shape their spatial extent.	}
	\label{fig:illustration}
\end{figure}

Previous studies have established several complementary aspects of impurity physics in flat-band superconductors. Real-space Bogoliubov-de Gennes (BdG) calculations have shown that density-of-states singularities and inequivalent sublattices strongly affect Shiba-state energies and localization in honeycomb, kagome, and Lieb lattices~\cite{BasakPtok2022}. For a quantum impurity coupled to a superconducting Richardson model, \v{Z}itko and Pave\v{s}i\'c obtained an analytically solvable flat-band limit and related it to a suitably rescaled zero-bandwidth superconducting model~\cite{ZitkoPavesic2022}. This connection explains the usefulness of a small effective bath for describing many-body YSR energies. However, determining spatially resolved spectral weights additionally requires the embedding of that effective bath orbital in the original lattice. More recently, the normal-state Kondo problem in an isolated flat band was studied in Ref.~\cite{YangLaw2026}. The authors showed that the spatial extent of the resulting Kondo screening cloud is bounded from below by a hybridization-weighted quantum metric. These developments motivate a many-body description that connects the microscopic superconducting impurity problem to its spatial spectroscopy. For a quantum impurity, the measured electron-addition and electron-removal spectral weights are determined by the squared moduli of many-body transition matrix elements, rather than components of a single-particle bound-state eigenvector. It is therefore necessary to distinguish the orbital structure controlling these spatial matrix elements from the effective coupling controlling the singlet-doublet energy difference. This distinction also determines what information about quantum geometry can be inferred from a given impurity configuration.

In this work, we consider a spin-$1/2$ Anderson impurity hybridized with a multiorbital, time-reversal-symmetric flat-band superconductor with uniform onsite spin-singlet pairing (see Fig.~\ref{fig:illustration} for illustration). We perform the superconducting Schrieffer-Wolff transformation~\cite{Schrieffer1966,PhysRevB.37.9312} before restricting the bath to an isolated target flat band. This construction retains the superconducting coherence factors and the virtual empty- and doubly occupied impurity configurations. As in the superconducting generalization of the Schrieffer-Wolff transformation~\cite{PhysRevB.37.9312}, the resulting interactions include anomalous scattering in addition to exchange and potential scattering. For an exactly flat band and time-reversal-compatible hybridization, the impurity couples to a single normalized
bath orbital. Its active-sector Hamiltonian contains an antiferromagnetic exchange $J_f$, a potential-scattering amplitude $W_f$, and an effective pairing amplitude
$\Delta_f=\Delta+Z_f$. The ground-state phase diagram was obtained from the effective active-sector Hamiltonian.

We also derive the spatial tunneling weights from many-body Lehmann matrix elements. For the isolated singlet--doublet transition, each local pole residue factorizes into an active-orbital transition weight and the local probability density of that orbital. The two bias polarities consequently share the same normalized spatial profile, although their integrated weights can differ. The quadratic spread of this profile includes the positive contribution from the quantum metric, hybridization weighting and phase structure. A dimerized Lieb lattice model is utilized to illustrate these distinctions. We also discuss how weak residual dispersion couples the active orbital to the dark sector and modifies the strict flat-band limit. A complementary real-space formulation in terms of compact localized states explains why a local source can generate an extended projected orbital even when the superconducting bath admits compact eigenstates.

The paper is organized as follows. We introduce the multiorbital superconducting Anderson impurity model in Sec.~\ref{sec:totalModel}. Sec.~\ref{sec:SWTansformation} derives the superconducting Schrieffer--Wolff Hamiltonian, and Sec.~\ref{sec:FBProjection} establishes its flat-band active-orbital reduction. Sec.~\ref{sec:YSRspectrum} determines the many-body multiplets and the singlet--doublet transition. The ground-state phase diagram was also obtained. Sec.~\ref{sec:YSRspec} connects the tunneling residues to the spatial profile of YSR spectroscopy and its quantum-geometric decomposition. Sec.~\ref{sec:lieb_lattice} presents the Lieb lattice model application. Finally, we conclude in Sec.~\ref{sec:discussion} with discussions about weak dispersion and the compact-localized-state interpretation. Technical derivations are provided in the Appendices.

\section{Anderson impurity model with superconductivity}\label{sec:totalModel}
We consider a single spin-1/2 Anderson impurity coupled to a multi-orbital superconductor. The total Hamiltonian can be expressed as
\begin{equation}
	\mathcal{H} = \mathcal{H}_d + \mathcal{H}_{\mathrm{SC}} + \mathcal{H}_V,
	\label{eq:modelHam}
\end{equation}
where
\begin{equation}
	\mathcal{H}_d = \epsilon_d \sum_{\sigma} n_{d\sigma} + U n_{d\uparrow} n_{d\downarrow},
	\label{eq:dHam}
\end{equation}
describes the localized impurity $d$ orbital with the single electron energy $\epsilon_d$, the occupancy number operator $n_{d\sigma} = d_{\sigma}^{\dagger}d_{\sigma}$ ($d_{\sigma}$ annihilates an impurity electron with spin index $\sigma$), and the onsite Coulomb repulsion strength $U>0$. For the singly occupied impurity charge state, the local constraint conditions are given by $\epsilon_d < 0$ and $\epsilon_d + U > 0$. We can further define the impurity charge excitation energies $E_0 = -\epsilon_d > 0$ and $E_2 = \epsilon_d + U > 0$. Physically, $E_0$ corresponds to the excitation energy for the $d^{1}\to d^{0}$ transition to the empty impurity charge state, while $E_2$ is the excitation energy for the $d^{1}\to d^{2}$ transition to the doubly occupied impurity charge state.

The second term in Eq.~\eqref{eq:modelHam} is 
\begin{equation}
\begin{aligned}
	\mathcal{H}_{\mathrm{SC}} = &\sum_{\mathbf{k}\alpha\beta\sigma} c^{\dagger}_{\mathbf{k}\alpha\sigma}
	\big[h_{\mathbf{k}\alpha\beta} -\mu \delta_{\alpha\beta}\big] c_{\mathbf{k}\beta\sigma}\\
	& +\sum_{\mathbf{k}\alpha}(\Delta c^{\dagger}_{\mathbf{k}\alpha\uparrow} c^{\dagger}_{-\mathbf{k}\alpha\downarrow} + \mathrm{h.c.}), 
\end{aligned}
\end{equation}
which describes a multi-orbital superconducting bath with uniform and real singlet pairing $\Delta$ and chemical potential $\mu$. $c^{\dagger}_{\mathbf{k}\alpha\sigma}$ and $c_{\mathbf{k}\alpha\sigma}$ are creation and annihilation operators for the conduction electrons with orbital index $\alpha$ and spin index $\sigma$, respectively.

The last term
\begin{equation}
	\mathcal{H}_V=\sum_{i\alpha\sigma} \big(V_{i\alpha} d^{\dagger}_{\sigma} c_{i\alpha\sigma} + V_{i\alpha}^{*} c_{i\alpha\sigma}^{\dagger}d_{\sigma} \big)
	\label{eq:HamV}
\end{equation}
provides the hybridization interaction between the localized and conduction electrons, with time-reversal-invariant and spin-independent bare hybridization factor $V_{i\alpha}$. Here $c_{i \alpha \sigma}$ is related to  $c_{\mathbf{k}\alpha \sigma}$ by the Fourier transformation $c_{i \alpha \sigma}=\frac{1}{\sqrt{N}}\sum_{\mathbf{k}}e^{i\mathbf{k}\cdot\mathbf{R}_{i}} c_{\mathbf{k}\alpha \sigma}$, with $N$ being the number of unit cells.

We first perform a unitary basis transformation for the normal-state part of the multi-orbital Hamiltonian $\mathcal{H}_{\mathrm{SC}}$ by setting $c_{\mathbf{k}\alpha\sigma}=\sum_{n} \chi_{\mathbf{k} \alpha n} \gamma_{\mathbf{k}n\sigma}$ with the band index $n$, which satisfies the eigenvalue equation $\sum_{\beta} h_{\mathbf{k}\alpha\beta} \chi_{\mathbf{k}\beta n} =\epsilon_{\mathbf{k}n} \chi_{\mathbf{k} \alpha n}$.
The normal-state part of $\mathcal{H}_{\mathrm{SC}}$ then becomes $\mathcal{H}_{\mathrm{norm}}=\sum_{\mathbf{k}n\sigma}\xi_{\mathbf{k}n}\gamma_{\mathbf{k}n\sigma}^{\dagger}\gamma_{\mathbf{k}n\sigma}$,
with $\xi_{\mathbf{k} n} = \epsilon_{\mathbf{k} n} -\mu.$ Meanwhile, the pairing term part takes the form $\mathcal{H}_{\Delta}=\sum_{\mathbf{k},nn'}\Big[\Delta_{\mathbf{k}nn'}\gamma_{\mathbf{k}n\uparrow}^{\dagger}\gamma_{-\mathbf{k}n'\downarrow}^{\dagger}+\mathrm{h.c.}\Big]$, with $\Delta_{\mathbf{k}nn'}=\Delta\sum_{\alpha} \chi_{\mathbf{k}\alpha n}^{*} \chi_{-\mathbf{k}\alpha n'}^{*}$. When the normal-state Hamiltonian preserves time‑reversal symmetry, we could choose the gauge such that $ \chi_{-\mathbf{k} \alpha n}=\chi_{\mathbf{k} \alpha n}^{*}$, then $\Delta_{\mathbf{k}nn'}=\Delta\sum_{\alpha} \chi_{\mathbf{k}\alpha n}^{*} \chi_{\mathbf{k}\alpha n'}
= \Delta\,\delta_{nn'}$. Accordingly, the uniform onsite pairing reduces exactly to constant intra-band pairing, and the superconducting term could be re-expressed as
\begin{equation}
	\mathcal{H}_{\mathrm{SC}}=\sum_{\mathbf{k}n\sigma}\xi_{\mathbf{k}n} \gamma_{\mathbf{k}n\sigma}^{\dagger}\gamma_{\mathbf{k}n\sigma}
	+\sum_{\mathbf{k}n}\Big(\Delta \gamma_{\mathbf{k}n\uparrow}^{\dagger}\gamma_{-\mathbf{k}n\downarrow}^{\dagger}+\mathrm{h.c.}\Big).
\end{equation}

Moreover, the hybridization interaction $\mathcal{H}_{V}$ transforms as
\begin{equation}
	\mathcal{H}_{V}=\sum_{\mathbf{k}n\sigma}\Big[V_{\mathbf{k} n}d_{\sigma}^{\dagger}\gamma_{\mathbf{k}n\sigma} + V_{\mathbf{k} n}^{*} \gamma_{\mathbf{k}n\sigma}^{\dagger}d_{\sigma} \Big],
	\label{eq:HamVgamma}
\end{equation}
where $V_{\mathbf{k}n}=\frac{1}{\sqrt{N}}\sum_{i\alpha}e^{i\mathbf{k}\cdot\mathbf{R}_{i}}\,V_{i\alpha} \chi_{\mathbf{k}\alpha n}$ corresponds to a band-resolved hybridization factor with nontrivial momentum dependence. It encodes the information of interference between bath Bloch states and the magnetic impurity~\cite{YangLaw2026}. This is an exact basis transformation, and no projection onto selected bands has been performed at this stage.

\section{Schrieffer-Wolff  transformation}\label{sec:SWTansformation}
To obtain an effective Hamiltonian that can be solved more easily, we can perform a Schrieffer-Wolff transformation~\cite{Schrieffer1966} that integrates out the high-energy states of impurity. It should be stressed that in a superconducting state, the conventional Schrieffer-Wolff  transformation is necessarily modified~\cite{PhysRevB.37.9312}, as the quasiparticles of the intermediate states involved in the elimination are no longer normal electronic elementary excitations, but the Bogoliubov quasiparticles, which are coherent superpositions of particle-like and hole-like electronic states.\\

\subsection{Multiband Bogoliubov transformation}
As $\Delta_{\mathbf{k}nn'} = \Delta\,\delta_{nn'}$, we can simply adopt the convention:
\begin{equation}
\begin{aligned}
	\gamma_{\mathbf{k} n \uparrow}=u_{\mathbf{k} n}\alpha_{\mathbf{k} n} - v_{\mathbf{k} n}\beta_{-\mathbf{k}n}^{\dagger},\\
   \gamma_{-\mathbf{k} n \downarrow}=u_{\mathbf{k} n}\beta_{-\mathbf{k} n} + v_{\mathbf{k} n}\alpha_{\mathbf{k}n}^{\dagger},
\end{aligned}
\end{equation}
with the Bogoliubov quasiparticle operators $\alpha_{\mathbf{k} n}, \beta_{-\mathbf{k} n}$, and the superconducting coherence factors $u_{\mathbf{k} n}^{2}=\frac{1}{2}\left(1 + \xi_{\mathbf{k} n}/	\mathcal{E}_{\mathbf{k} n}\right)$, $v_{\mathbf{k} n}^{2}=\frac{1}{2}\left(1 - \xi_{\mathbf{k} n}/	\mathcal{E}_{\mathbf{k} n}\right)$. Here, $\mathcal{E}_{\mathbf{k}n} = \sqrt{\xi_{\mathbf{k}n}^{2}+ \Delta^{2}}$ is the corresponding Bogoliubov quasiparticle energy. The nonzero amplitude $u_{\mathbf{k}n}v_{\mathbf{k} n}=\Delta/2\mathcal{E}_{\mathbf{k} n}$ also reflects the particle-hole correlations. For the singlet $s$-wave superconducting state we considered in this work, we further have $\xi_{\mathbf{k} n} = \xi_{\mathbf{-k} n}$, $u_{\mathbf{k}n}=u_{-\mathbf{k}n}$ and $v_{\mathbf{k}n}=v_{-\mathbf{k}n}$.

In terms of the Bogoliubov quasiparticles, the Hamiltonian of the multi-band superconducting bath becomes
\begin{equation}
	\mathcal{H}_{\mathrm{SC}}=\sum_{\mathbf{k} n}	\mathcal{E}_{\mathbf{k} n}\left(\alpha_{\mathbf{k} n}^{\dagger}\alpha_{\mathbf{k} n}+\beta_{\mathbf{k} n}^{\dagger}\beta_{\mathbf{k} n}\right)+\mathrm{const}.
	\label{eq:ScHam}
\end{equation}

The hybridization term $\mathcal{H}_{V}$ also contains both Bogoliubov  quasiparticle creation and annihilation operators, which reads
\begin{widetext}
\begin{equation}
	\begin{aligned}
		\mathcal{H}_{V}
		&=\sum_{\mathbf{k}n}\Big\{ V_{\mathbf{k}n}\big[d_{\uparrow}^{\dagger}\big(u_{\mathbf{k}n}\alpha_{\mathbf{k}n} - v_{\mathbf{k}n}\beta_{-\mathbf{k}n}^{\dagger}\big)
		+d_{\downarrow}^{\dagger}\big(u_{\mathbf{k}n}\beta_{\mathbf{k}n}+ v_{\mathbf{k}n}\alpha_{-\mathbf{k}n}^{\dagger}\big)\big]\\
		&\quad + V_{\mathbf{k}n}^{*}  \big[\big(u_{\mathbf{k}n}\alpha_{\mathbf{k}n}^{\dagger} - v_{\mathbf{k}n}\beta_{-\mathbf{k}n}\big)d_{\uparrow}
		+\big(u_{\mathbf{k}n}\beta_{\mathbf{k}n}^{\dagger} + v_{\mathbf{k}n}\alpha_{-\mathbf{k}n}\big)d_{\downarrow}\big] \Big\}.
		\label{eq:HamVBogo}
	\end{aligned}
\end{equation}
\end{widetext}

\subsection{Schrieffer-Wolff  transformation with superconductivity}
The Schrieffer-Wolff transformation integrating out the high-energy charge  states of the impurity could give a low-energy effective Hamiltonian. The Anderson model Eq.~\eqref{eq:modelHam} can be re-written in terms of the Bogoliubov quasiparticles as $\mathcal{H}=\mathcal{H}_{0}+\mathcal{H}_{V}$, where $\mathcal{H}_{0}$ is a summation of Eqs.~\eqref{eq:dHam} and \eqref{eq:ScHam}, and $\mathcal{H}_{V}$ is given by Eq.~\eqref{eq:HamVBogo}. We choose the generator $\mathcal{S}$ of the canonical transformation such that $[\mathcal{H}_{0},\mathcal{S}] =\mathcal{H}_{V}$, and the  desired generator of the Schrieffer-Wolff transformation in the superconducting state is given by
\begin{widetext}
\begin{equation}
	\begin{aligned}
		\mathcal{S}=\sum_{\mathbf{k}n}V_{\mathbf{k} n}^*\Bigg\{
		&u_{\mathbf{k} n}\left[A_{\mathbf{k} n}^{(0)}(1-n_{d\downarrow})+A_{\mathbf{k} n}^{(2)}n_{d\downarrow}\right]\alpha_{\mathbf{k} n}^{\dagger}d_{\uparrow}
		+ v_{\mathbf{k} n} \left[B_{\mathbf{k} n}^{(0)}(1-n_{d\downarrow})+B_{\mathbf{k} n}^{(2)}n_{d\downarrow}\right]\beta_{-{\mathbf{k} n}}d_{\uparrow}\\
		+&u_{\mathbf{k}n}\left[A_{\mathbf{k} n}^{(0)}(1-n_{d\uparrow})+A_{\mathbf{k} n}^{(2)}n_{d\uparrow}\right]\beta_{\mathbf{k} n}^{\dagger}d_{\downarrow}
		- v_{\mathbf{k} n} \left[B_{\mathbf{k} n}^{(0)}(1-n_{d\uparrow})+B_{\mathbf{k} n}^{(2)}n_{d\uparrow}\right]\alpha_{-{\mathbf{k} n}}d_{\downarrow}
		\Bigg\}
		-\mathrm{h.c.}
		\label{eq:generator}
	\end{aligned}
\end{equation}
with $A_{\mathbf{k} n}^{(0)}=\frac{1}{\mathcal{E}_{\mathbf{k} n}-\epsilon_{d}}$, $A_{\mathbf{k} n}^{(2)}=\frac{1}{\mathcal{E}_{\mathbf{k} n}-\epsilon_{d}-U}$, $B_{\mathbf{k} n}^{(0)}=\frac{1}{\mathcal{E}_{-\mathbf{k} n}+\epsilon_{d}}$ and $B_{\mathbf{k} n}^{(2)}=\frac{1}{\mathcal{E}_{-\mathbf{k} n}+\epsilon_{d}+U}$. One can readily verify $\mathcal{S}^{\dagger}=-\mathcal{S}$ and $[\mathcal{H}_{0},\mathcal{S}] =\mathcal{H}_{V}$. Up to second order, we have $\mathcal{H}_{\mathrm{SW}}=\mathcal{H}_{0}+\frac{1}{2}\left[S,\mathcal{H}_{V}\right]$, and 
we can further decompose $\mathcal{H}_{\mathrm{SW}}$ as~\cite{PhysRevB.37.9312}
\begin{equation}
	\mathcal{H}_{\mathrm{SW}} = \mathcal{H}_{0} + \mathcal{H}_{\mathrm{spin-flip}}+ \mathcal{H}_{\mathrm{scattering}}+\mathcal{H}_{\mathrm{quasispin-flip}},
	\label{eq:SWHam}
\end{equation}
with 
\begin{align}
	    \mathcal{H}_{\text{spin-flip}} &= -\frac12 \sum_{\mathbf{k}n \mathbf{k}'n'\sigma} J_{\mathbf{k}n\mathbf{k}'n'}\,\gamma^{\dagger}_{\mathbf{k}'n'-\sigma} \gamma_{\mathbf{k}n \sigma}
	    d^{\dagger}_{\sigma} d_{-\sigma}
	    - \sum_{\mathbf{k}n \mathbf{k}'n'\sigma}
	    \sigma\bigl(T_{\mathbf{k}n\mathbf{k}'n'}\,\gamma^{\dagger}_{\mathbf{k}'n'-\sigma} \gamma^{\dagger}_{-\mathbf{k} n -\sigma}
	    d^{\dagger}_{\sigma} d_{-\sigma} + \text{h.c.}\bigr),\\
		\mathcal{H}_{\text{scattering}} &= \frac12 \sum_{\mathbf{k}n\mathbf{k}'n'\sigma,\eta}
		W^{\eta}_{\mathbf{k}n\mathbf{k}'n'} n^{\eta}_{-\sigma}
		\gamma^{\dagger}_{\mathbf{k}'n'\sigma} \gamma_{\mathbf{k}n \sigma} \quad + \sum_{\mathbf{k}n\mathbf{k}'n'\sigma,\eta}
		\sigma\bigl(Z^{\eta}_{\mathbf{k}n\mathbf{k}'n'} n^{\eta}_{-\sigma}
		\gamma_{\mathbf{k}'n' \sigma}^{\dagger} \gamma_{-\mathbf{k}n -\sigma}^{\dagger}+ \text{h.c.}\bigr), \label{eq:anomalousScattering}\\
		\mathcal{H}_{\text{quasispin-flip}} &= -\frac12 \sum_{\mathbf{k}n \mathbf{k}'n'}
		\bigl(K_{\mathbf{k}n \mathbf{k}'n'}\,
		\gamma^{\dagger}_{\mathbf{k}'n'\uparrow} \gamma^{\dagger}_{\mathbf{k}n\downarrow}
		d_{\downarrow} d_{\uparrow} + \text{h.c.}\bigr)
		+ \sum_{\mathbf{k}n \mathbf{k}'n'\sigma}
		\sigma\bigl(L_{\mathbf{k}n \mathbf{k}'n'}\,
		\gamma^{\dagger}_{\mathbf{k}'n' -\sigma} \gamma_{-\mathbf{k}n -\sigma}
		d_{\sigma} d_{-\sigma} + \text{h.c.}\bigr),
		\label{eq:swHam3}
\end{align}
\end{widetext}
where $\sigma=\pm\frac12$, $\eta=\pm$, $n_{\sigma}^{+}=n_{d\sigma}$ and $n_{\sigma}^{-}=1-n_{d\sigma}$. The explicit expressions of the coefficient matrix elements $W_{\mathbf{k}n\mathbf{k}'n'}^{\eta}$,  $Z_{\mathbf{k}n\mathbf{k}'n'}^{\eta}$, $J_{\mathbf{k}n\mathbf{k}'n'}$,
$T_{\mathbf{k}n \mathbf{k}'n'}$, $K_{\mathbf{k}n \mathbf{k}'n'}$ and $L_{\mathbf{k}n \mathbf{k}'n'}$ are given in  Appendix~\ref{sec:appendix1}.

Physically, $\mathcal{H}_{\text{spin-flip}}$ describes the $d$-electron spin‑flip processes, $\mathcal{H}_{\text{scattering}}$ describes the potential and anomalous scatterings of conduction electrons off the occupied and unoccupied $d$ orbital, and $\mathcal{H}_{\text{quasispin-flip}}$ induces local $d$-electron pairing correlations due to a proximity effect with the conduction‑electron pairing interactions.

To proceed, we define the projection operator
\begin{equation}
	\mathcal{P}_1 = |{\uparrow}\rangle_d \langle{\uparrow}| + |{\downarrow}\rangle_d \langle{\downarrow}|,
	\label{eq:Projector}
\end{equation}
which retains only the states with exactly one $d$‑electron at the impurity. After projecting the transformed Hamiltonian Eq.~\eqref{eq:SWHam} into the single‑occupancy subspace, we can obtain the low-energy effective Hamiltonian, with the most general second‑order structure as
\begin{widetext}
\begin{equation}
	\begin{aligned}
	\mathcal{H}_{\mathrm{eff}} = \mathcal{P}_1\mathcal{H}_{\mathrm{SW}}\mathcal{P}_1
		=  &\mathcal{H}_{\mathrm{SC}} - \sum_{\mathbf{k}n \mathbf{k}'n'} J_{\mathbf{k}n \mathbf{k}'n'}\,\mathbf{S}_{d}\cdot\mathbf{s}_{\mathbf{k}n \mathbf{k}'n'}
		- \sum_{\mathbf{k}n \mathbf{k}'n'}\Big[T_{\mathbf{k}n \mathbf{k}'n'}\,\mathbf{S}_{d}\cdot\mathbf{t}_{\mathbf{k}n \mathbf{k}'n'}^{\dagger}+\mathrm{h.c.}\Big]\\
		&+ \sum_{\mathbf{k}n \mathbf{k}'n'\sigma} W_{\mathbf{k}n \mathbf{k}'n'}\gamma_{\mathbf{k}'n' \sigma}^{\dagger}\gamma_{\mathbf{k}n \sigma} + \sum_{\mathbf{k}n \mathbf{k}'n'} \Big[ Z_{\mathbf{k}n \mathbf{k}'n'} (\gamma_{\mathbf{k}'n'\uparrow}^{\dagger} \gamma_{-\mathbf{k}n \downarrow}^{\dagger} - \gamma_{\mathbf{k}'n'\downarrow}^{\dagger} \gamma_{-\mathbf{k}n \uparrow}^{\dagger})  +  \mathrm{h.c.}\Big],
		\label{eq:HeffSW}
	\end{aligned}
\end{equation}
\end{widetext}
with
\begin{align}
	J_{\mathbf{k}n\mathbf{k}'n'} &=  W_{\mathbf{k}n\mathbf{k}'n'}^{+} - W_{\mathbf{k}n\mathbf{k}'n'}^{-},\\
	T_{\mathbf{k}n\mathbf{k}'n'} &=  Z_{\mathbf{k}n\mathbf{k}'n'}^{+} - Z_{\mathbf{k}n\mathbf{k}'n'}^{-},\\
	W_{\mathbf{k}n\mathbf{k}'n'} &= \frac{1}{4} \big(W_{\mathbf{k}n\mathbf{k}'n'}^{+} + W_{\mathbf{k}n\mathbf{k}'n'}^{-}\big),\\
	Z_{\mathbf{k}n\mathbf{k}'n'} &= \frac{1}{4} \big( Z_{\mathbf{k}n\mathbf{k}'n'}^{+}+Z_{\mathbf{k}n\mathbf{k}'n'}^{-}\big),
\end{align}
and
\begin{align}
	\mathbf{S}_d &=\frac{1}{2} \sum_{\sigma \sigma '}  d_{\sigma}^{\dagger}\,\boldsymbol{\sigma}_{\sigma\sigma'}\,d_{\sigma'},\\
	\mathbf{s}_{\mathbf{k}n \mathbf{k}'n'} &=\frac{1}{2}\sum_{\sigma \sigma '} \gamma_{ \mathbf{k}'n'\sigma}^{\dagger}\,\boldsymbol{\sigma}_{\sigma\sigma'}\,\gamma_{\mathbf{k}n \sigma'},\\
	\mathbf{t}_{\mathbf{k}n \mathbf{k}'n'}^{\dagger}&=\frac{1}{2} \sum_{\sigma \sigma '} \gamma_{\mathbf{k}'n' \sigma}^{\dagger} \left(\boldsymbol{\sigma}\,i\sigma_{y}\right)_{\sigma\sigma'}\gamma_{-\mathbf{k}n \sigma'}^{\dagger}.
\end{align}
Therefore, within full formalism, the single‑occupancy subspace contains not only the conventional $\gamma^{\dagger} \gamma$‑type Kondo exchange but also, in general, anomalous triplet‑exchange interactions.
The two matrix elements $K_{\mathbf{k}n \mathbf{k}'n'}$ and $L_{\mathbf{k}n \mathbf{k}'n'}$ in $\mathcal{H}_{\text{quasispin-flip}} $ multiply operators $d_{\uparrow}^{\dagger}d_{\downarrow}^{\dagger}$, and $d_{\downarrow}d_{\uparrow}$. Upon strict projection into the impurity single‑occupancy subspace, we have $\mathcal{P}_1\,d_{\uparrow}^{\dagger}d_{\downarrow}^{\dagger}\,\mathcal{P}_1 =0$, and $\mathcal{P}_1\,d_{\downarrow}d_{\uparrow}\,\mathcal{P}_1=0$. Consequently, $\mathcal{P}_1\,\mathcal{H}_{\mathrm{quasispin-flip}}\,\mathcal{P}_1=0$. Thus we can ignore this sector in the single‑occupancy subspace that  we are focusing on in this work. This elimination is well justified within the quantum impurity model and is a reasonable approximation.

\begin{figure*}[t]
	\centering
	\includegraphics[width=17.5cm]{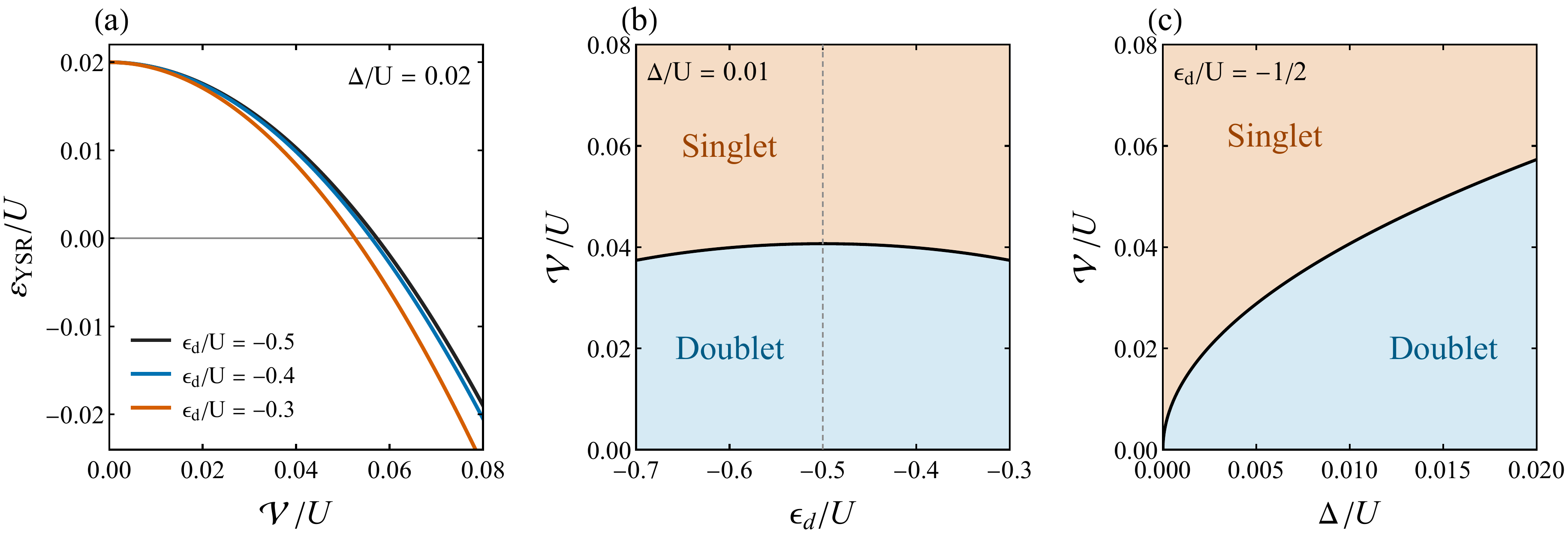}
	\caption{YSR excitation and ground-state phase diagrams of the second-order active-orbital Hamiltonian Eq.~\eqref{eq:Hamact}. (a) Signed singlet–doublet energy difference $\varepsilon_{\mathrm{YSR}}=E_S-E_{D_{-}}$ as a function of the total projected hybridization $\mathcal V$, for $\Delta/U=0.02$ and the indicated impurity energies. Positive and negative values identify doublet and singlet ground states, respectively; the positive excitation energy is $\Omega_{\mathrm{YSR}}=|\varepsilon_{\mathrm{YSR}}|$. (b) Ground-state phase diagram in the $(\epsilon_d/U,\mathcal V/U)$ plane at $\Delta/U=0.01$. The dashed vertical line marks impurity particle–hole symmetry. (c) Phase diagram in the $(\Delta/U,\mathcal V/U)$ plane at $\epsilon_d/U=-1/2$. Solid black curves in (b) and (c) correspond to a quantum phase transition and satisfy $\varepsilon_{\mathrm{YSR}} = 0$. All energies are expressed in units of $U$. }
	\label{fig:PD}
\end{figure*}

\section{Flat band subspace projection}\label{sec:FBProjection}
We now restrict the effective Hamiltonian  Eq.~\eqref{eq:HeffSW} to a single isolated, exactly flat band, labeled by $n=0$, with the chemical potential fixed at its energy, $\xi_{\mathbf{k}0}=0$ for all $\mathbf{k}$. The separation from the remaining dispersive bands is $\delta_{\mathrm{FB}}=\min_{\mathbf{k},n\ne0}|\xi_{\mathbf{k}n}|$. In this paper, we work in the energy regime $|\Delta| \ll\delta_{\mathrm{FB}}\ll E_0,E_2$ and retain only the target-band contribution. Hereafter,  the band index is suppressed as $|\chi_{\mathbf{k}0}\rangle \to |\chi_{\mathbf{k}}\rangle$  for notational simplicity. Consequently, for all $\mathbf{k}$ within the flat band, $\mathcal{E}_{\mathbf{k}}=|\Delta|$, $u_{\mathbf{k}}^{2}=v_{\mathbf{k}}^{2}=\frac{1}{2}$, $u_{\mathbf{k}}v_{\mathbf{k}}=\frac{1}{2} \mathrm{sgn}(\Delta)$. Since $\mathcal{E}_{\mathbf{k}}$, $u_{\mathbf{k}}$, and $v_{\mathbf{k}}$ are all independent of $\mathbf{k}$, all normal‑exchange vertices can be refactorized.

Within the flat band subspace,  we can obtain 
\begin{equation}
	J_{\mathbf{k}\mathbf{k}'}= - 2 V_{\mathbf{k}} V_{\mathbf{k}'}^{*} \left( \frac{E_{0}}{E_{0}^{2}-\Delta^{2}}+\frac{E_{2}}{E_{2}^{2}-\Delta^{2}}\right).
	\label{eq:JcouplingEff}
\end{equation}
Further define the total projected hybridization strength $\mathcal{V}=\sqrt{\sum_{\mathbf{k} }|V_{\mathbf{k}} |^{2}}$, the  normalized active bath fermion $f_{\sigma}=\frac{1}{\mathcal{V}}\sum_{\mathbf{k} }V_{\mathbf{k}} \,\gamma_{\mathbf{k}\sigma}$ and the corresponding spin operator $\mathbf{s}_f =\frac{1}{2} \sum_{\sigma \sigma '}  f_{\sigma}^{\dagger}\,\boldsymbol{\sigma}_{\sigma\sigma'}\,f_{\sigma'}$, as shown in Ref.~\cite{YangLaw2026}, we have (see the derivation in Appendix~\ref{sec:appendix2})
\begin{equation}
			\mathcal{H}_J = -\sum_{\mathbf{k} \mathbf{k}'} J_{\mathbf{k} \mathbf{k}'}\,\mathbf{S}_{d}\cdot\mathbf{s}_{\mathbf{k} \mathbf{k}'}  = J_{f}\mathbf{S}_{d}\cdot \mathbf{s}_{f},
\end{equation}
with $J_{f}= 2 \mathcal{V}^{2}\left( \frac{E_{0}}{E_{0}^{2}-\Delta^{2}}+\frac{E_{2}}{E_{2}^{2}-\Delta^{2}}\right)$, which yields an effective magnetic exchange between the impurity spin and the spin of the active bath orbital. Physically, $f_\sigma$ annihilates an electron with spin $\sigma$ in the normalized bath orbital selected by the impurity hybridization. Its momentum-space composition is determined by the band-projected hybridization amplitudes $V_{\mathbf{k}}$, which encode both the impurity coupling geometry and the Bloch-wave-function structure of the flat band. The normalization ensures the canonical anticommutation relation \(\{f_\sigma,f_{\sigma'}^\dagger\}=\delta_{\sigma\sigma'}\).

For $0<|\Delta|<E_{0},\,E_{2}$ always satisfied in this work, we have $J_{f}> 0$, which corresponds to the antiferromagnetic exchange. To ensure the validity of the flat-band projection, we have also assumed $\mathcal{V} \ll\delta_{\mathrm{FB}}$ such that $J_f \ll\delta_{\mathrm{FB}}$. In the limit $|\Delta|\ll E_{0},\,E_{2}$,
the Taylor series expansion gives
\begin{equation}
	J_{f}=2\mathcal{V}^{2}\left(\frac{1}{E_{0}}+\frac{1}{E_{2}}\right)
	+2\mathcal{V}^{2}\Delta^{2}\left(\frac{1}{E_{0}^{3}}+\frac{1}{E_{2}^{3}}\right)+\cdots.
\end{equation}
Therefore the previously used expression $J_{f}=2\mathcal{V}^{2}\big(E_{0}^{-1}+E_{2}^{-1}\big)$ in Ref.~\cite{YangLaw2026} is the $|\Delta|/E_{0,2}\to 0$ limit of our result. Note that the leading correction scales as $\Delta^{2}/E_{0,2}^{2}$, rather than linear in $|\Delta|/E_{0,2}$. Under impurity particle‑hole symmetry $E_{0}=E_{2}=U/2$, which yields
\begin{equation}
	J_{f}=\frac{8U\mathcal{V}^{2}}{U^{2}-4 \Delta^{2}}.
\end{equation}
In the $|\Delta|/E_{0,2}\to 0$ limit we recover $J_{f}=8\mathcal{V}^{2}/U$.

Up to an additive constant, the potential-scattering term takes the form
\begin{equation}
	\mathcal{H}_{\mathrm{pot}}=W_f(n_f-1),
\end{equation}
where $n_f=f_\uparrow^\dagger f_\uparrow
+f_\downarrow^\dagger f_\downarrow$ and $W_{f}=\frac{\mathcal{V}^{2}}{2}\left(\frac{E_{0}}{E_{0}^{2}-\Delta^{2}}-\frac{E_{2}}{E_{2}^{2}-\Delta^{2}}\right)$.
In this convention, potential scattering shifts the empty and doubly occupied configurations of the active bath orbital by $-W_f$ and $+W_f$, respectively, and vanishes in its singly occupied sector. Moreover, the coefficient $W_f$ reflects the imbalance between virtual empty- and doubly occupied impurity configurations. It changes sign under $E_0\leftrightarrow E_2$ and vanishes at the impurity particle--hole symmetric point $E_0=E_2$.

Within the strictly flat band, the anomalous scattering part can be written as 
\begin{equation}
	\mathcal{H}_{\mathrm{anom}}=\Bigl(Z_{f}\,f_{\uparrow}^{\dagger}f_{\downarrow}^{\dagger}+\mathrm{h.c.}\Bigr),
\end{equation}
with $Z_f =  - \frac{\mathcal{V}^2 \Delta}{2}  \left( \frac{1}{E_{0}^{2}-\Delta^{2}} + \frac{1}{E_{2}^{2}-\Delta^{2}} \right)$, which is a local anomalous scattering amplitude. It contains an explicit factor of $\Delta$ and vanishes in the normal-state limit. This correction to the effective pairing term should be distinguished from a renormalization of the microscopic pairing interaction.

In general multiband models, $T_{\mathbf{k}n \mathbf{k}'n'}=Z_{\mathbf{k}n \mathbf{k}'n'}^{+}-Z_{\mathbf{k}n \mathbf{k}'n'}^{-}$ is non‑vanishing. It couples to the impurity spin and generates equal‑spin Cooper pairs. For the strictly flat target band,  we simply have $\mathcal{H}_{\mathrm{tri}}=0$ due to fermionic antisymmetry, as discussed in Appendix~\ref{sec:appendix2}, thus we can safely ignore this term.

After the flat-band subspace projection, we can obtain the effective Hamiltonian as 
\begin{equation}
	\begin{aligned}
		\mathcal{H}_{\mathrm{eff}}^{\mathrm{FB}}
		&= \mathcal{P}_{\mathbf k} \mathcal{H}_{\mathrm{SC}}\mathcal{P}_{\mathbf k}
		+ J_f \mathbf{S}_d \cdot \mathbf{s}_f +  W_f (n_f - 1) \\
		&\quad+ (Z_f f_{\uparrow}^{\dagger} f_{\downarrow}^{\dagger} + \mathrm{h.c.} ),
		\label{eq:totalActiveHam}
	\end{aligned}
\end{equation}
where $\mathcal{P}_{\mathbf k} = |\chi_{\mathbf k}\rangle\langle\chi_{\mathbf k}|$ is the flat band projector. Meanwhile, the flat band superconducting bath can be decomposed into an active BCS orbital and a fully decoupled dark BCS sector as
\begin{equation}
	\mathcal{H}_{\mathrm{SC}}^{\mathrm{FB}} = \mathcal{P}_{\mathbf k} \mathcal{H}_{\mathrm{SC}}\mathcal{P}_{\mathbf k}
	= \Delta \left(f_{\uparrow}^{\dagger} f_{\downarrow}^{\dagger} + \mathrm{h.c.}\right)
	+ \mathcal{H}_{\mathrm{SC}}^{\mathrm{dark}}.
\end{equation}
The dark part contains the flat-band operators orthogonal to $f_\sigma$, which carry the remaining macroscopic flat-band degeneracy but do not couple to the impurity. Then the Hamiltonian for the active‑sector reads
\begin{equation}
	\mathcal{H}_\text{act} =  J_f \mathbf{S}_d \cdot \mathbf{s}_f + \Bigl( \Delta_f f^\dagger_\uparrow f^\dagger_\downarrow + \mathrm{h.c.}\Bigr) + W_f (n_f - 1),
	\label{eq:Hamact}
\end{equation}
with $\Delta_f = \Delta + Z_f$. This constitutes one of the central results of this work. Here, $J_f$, $Z_f$ and $W_f$ describe spin exchange, scalar anomalous scattering, and potential scattering, respectively. They are all proportional to the square of the  total projected hybridization strength $\mathcal{V}^2$, which encodes the information of interference between bath Bloch states and the magnetic impurity. Moreover, the momentum dependence of $V_{\mathbf{k}}/\mathcal V$ determines the spatial structure of the active orbital, as will be discussed later.

\section{Many-body YSR excitations and the singlet–doublet transition}\label{sec:YSRspectrum}
The active Hamiltonian Eq.~\eqref{eq:Hamact} acts on an eight-dimensional Hilbert space formed by the impurity spin and the four Fock states of the active bath orbital. Although superconducting pairing does not conserve \(n_f\), the bath parity $P_f=(-1)^{n_f}$ remains conserved. Since the impurity is restricted to single occupancy, the total parity of the active impurity–bath system is $P_{\mathrm{tot}}=(-1)^{n_d+n_f}=-P_f$. The dark sector is kept in its superconducting ground state throughout the following analysis.

\begin{table}[b]
	\caption{Many-body multiplets of the active impurity--bath Hamiltonian,
		with $E_f=\sqrt{W_f^2+|\Delta_f|^2}$ and a common energy offset
		omitted. The spin multiplicity is $g=2S_{\mathrm{tot}}+1$.
		The active bath orbital has parity $P_f=(-1)^{n_f}$. Since the
		impurity is singly occupied, the total parity of the active system
		is $P_{\mathrm{tot}}=(-1)^{n_d+n_f}=-P_f$.}
	\label{tab:active_multiplets}
	\centering
	\begin{tabular*}{\columnwidth}{@{\extracolsep{\fill}}lcccc@{}}
		\toprule
		\hline
		\hline
		Multiplet & Energy & $g$ & $P_f$ & $P_{\mathrm{tot}}$ \\
		\midrule
		\hline
		Lower doublet $D_-$ & $-E_f$    & 2 & Even & Odd  \\
		Upper doublet $D_+$ & $+E_f$    & 2 & Even & Odd  \\
		Singlet $S$         & $-3J_f/4$ & 1 & Odd  & Even \\
		Triplet $T$         & $+J_f/4$  & 3 & Odd  & Even \\
		\bottomrule
		\hline
		\hline
	\end{tabular*}
\end{table}

In the even-bath-parity sector, the active orbital has zero spin, and the exchange term vanishes identically. For either impurity spin orientation, the Hamiltonian in the basis $\{|0\rangle_f,|2\rangle_f\}$, with $|2\rangle_f=f_\uparrow^\dagger f_\downarrow^\dagger|0\rangle_f$, is given by 
\begin{equation}
\mathcal{H}_{\mathrm{even}}
= \begin{pmatrix}
	-W_f&\Delta_f\\
	\Delta_f&W_f
\end{pmatrix}.
\end{equation}
Here, $\Delta_f$ is real under our phase convention. Its eigenvalues are \(\pm E_f\), where $E_f=\sqrt{W_f^2+\Delta_f^2}$.
Each eigenvalue is twofold degenerate because the impurity spin remains unscreened. The lower doublet is
\begin{equation}
|D_{-,\sigma} \rangle = \left(
u_f|0\rangle_f-\operatorname{sgn}(\Delta_f)v_f|2\rangle_f
\right)|\sigma\rangle_d,
\end{equation}
with $u_f^2=\frac12\left(1+W_f/E_f\right)$, and  $v_f^2=\frac12\left(1-W_f/E_f \right)$.

In the odd-bath-parity sector, $n_f=1$, both the pairing term and $W_f(n_f-1)$ vanish. The Hamiltonian reduces to the exchange coupling between two spin-$1/2$ degrees of freedom. The resulting impurity–bath singlet is
\begin{equation}
|S\rangle
=\frac{1}{\sqrt2} \left( |\uparrow\rangle_f|\downarrow\rangle_d-
	|\downarrow\rangle_f|\uparrow\rangle_d \right),
\end{equation}
with singlet state energy $E_S=-\frac34J_f$, whereas the three triplet states have energy $E_T=J_f/4$.

Table~\ref{tab:active_multiplets} summarizes the eight eigenstates of the active Hamiltonian. In the even-parity sector of the active bath orbital, pairing mixes the empty and doubly occupied configurations. Both configurations have zero spin, so the impurity spin gives rise to a twofold degeneracy at each energy, $\pm E_f$. In the odd-bath-parity sector, the active orbital is singly occupied, and its spin couples to the impurity spin to form a singlet or a triplet.

For antiferromagnetic exchange $J_f>0$, the ground state is determined by the competition between the lower doublet and the impurity–bath singlet. We define the signed YSR singlet–doublet energy difference as
\begin{equation}
	\varepsilon_{\mathrm{YSR}}
	\equiv E_S-E_{D_{-}}
	=E_f-\frac34J_f.
\end{equation}
Positive and negative values of \(\varepsilon_{\mathrm{YSR}}\) correspond to doublet and singlet ground states, respectively. The positive excitation energy between these opposite-parity states is $\Omega_{\mathrm{YSR}}=|\varepsilon_{\mathrm{YSR}}|$. Single-electron tunneling connects the two parity sectors and produces spectral poles at $\omega=\pm\Omega_{\mathrm{YSR}}$. These poles constitute subgap YSR excitations when $\Omega_{\mathrm{YSR}}<|\Delta|$, and their spatial structure and spectral weights will be  discussed in Sec.~\ref{sec:YSRspec}. The zero‑energy $\varepsilon_{\mathrm{YSR}} = 0$ crossing condition for the singlet‑doublet quantum phase transition reads
\begin{equation}
	\frac34J_f=\sqrt{W_f^2+\Delta_f^2}.
\end{equation}
This is a crossing between states of different total spin and fermion parity. Within the present model, the doublet is stabilized by pairing in the active orbital, whereas the singlet gains the exchange energy \(-3J_f/4\). The transition therefore reflects the competition between superconducting pairing and impurity–bath singlet formation.

Fig.~\ref{fig:PD} shows the signed YSR energy $\varepsilon_{\mathrm{YSR}}$ and the ground-state phase diagrams obtained from the second-order effective Hamiltonian Eq.~\eqref{eq:Hamact}. At fixed \(\Delta\), increasing \(\mathcal V\) drives a transition from the odd-total-parity doublet to the even-total-parity singlet. The phase boundary is invariant under \(E_0\leftrightarrow E_2\), or equivalently \(\epsilon_d\leftrightarrow-U-\epsilon_d\).  At the particle‑hole symmetric point, we can obtain
\begin{equation}
	\mathcal{V}_{c}^{2}=\frac{|\Delta|\left(U^{2}-4\Delta^{2}\right)}{6U+4|\Delta|}.
\end{equation}
For the $|\Delta|/U\ll1$ limit, the critical hybridization satisfies \(\mathcal V_c^2\simeq U |\Delta|/6\). Increasing the superconducting gap therefore raises the hybridization required for singlet formation. It should be stressed that, in Fig.~\ref{fig:PD}, we did not utilize the bare hybridization strength $V_{i\alpha}$, but always adopted the total projected hybridization strength $\mathcal{V}=\sqrt{\sum_{\mathbf{k} }|V_{\mathbf{k}} |^{2}}$, which measures the extent to which the bath orbital selected by the real-space amplitudes $V_{i\alpha}$ overlaps with the target flat band. At fixed
$V_{i\alpha}$, a change in the orbital composition or relative phases of the Bloch wave functions can modify this overlap and thereby shift both the YSR excitation energy and the critical bare hybridization for the singlet--doublet transition. Within the single-active-orbital description, the resulting phase boundaries collapse onto a common curve when plotted against $\mathcal V/U$ at fixed $\Delta/U$. Systems on this common curve can nevertheless exhibit distinct spatial distributions of the YSR spectral weight, which retain information about the momentum dependence of the projected hybridization.

\section{Many-body YSR spectroscopy and quantum-geometric STM signatures}\label{sec:YSRspec}
\begin{figure}[t]
	\centering
	\includegraphics[width=8.6cm]{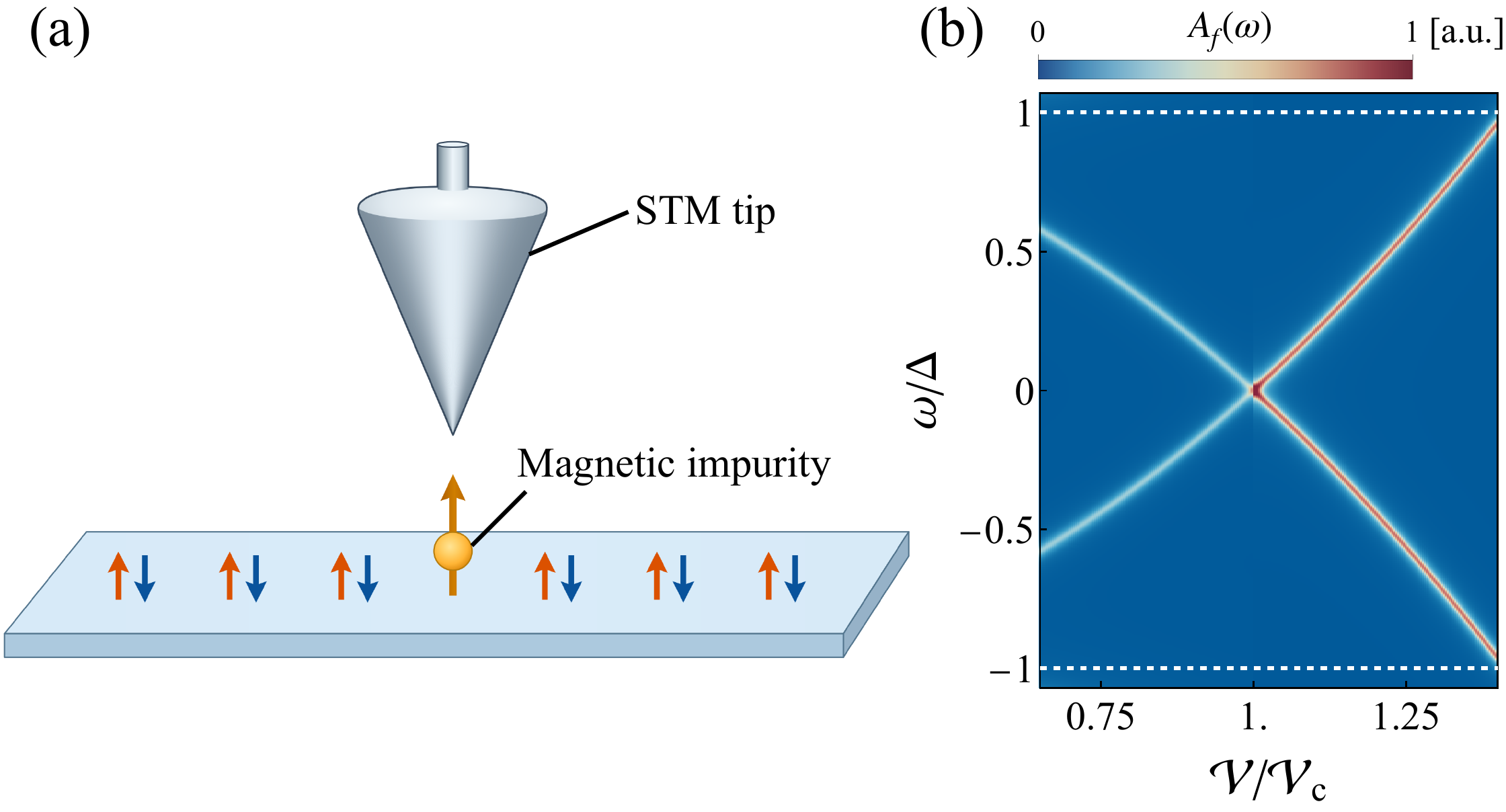}
	\caption{(a) Schematic illustration of the STM measurement of the YSR state. (b) Zero-temperature subgap spectral function $A_f(\omega)$ of the active bath orbital under impurity particle-hole symmetry. Away from the critical coupling $\mathcal V_c$, the electron-addition and electron-removal branches occur at $\omega=\pm\Omega_{\mathrm{YSR}}$, while the two branches move toward zero energy as the coupling approaches $\mathcal V_c$. The zero-energy crossing marks a quantum phase transition accompanied by a change in total fermion parity. The white dashed lines mark the superconducting gap of the bath. In the numerical calculation, we set $\Delta/U=10^{-3}$, and a Lorentzian function with half-width $\Gamma/\Delta=0.02$ has been utilized to replace the Dirac delta function.}
	\label{fig:STM}
\end{figure}

Experimentally, scanning tunneling microscopy (STM) provides a powerful tool for studying impurity physics due to its high spatial and energy resolution~\cite{17nh-csbr, Mnard2015}, which has the ability to examine the impurity effects on the single-atom level [see Fig.~\ref{fig:STM}(a)]. The singlet--doublet energy difference fixes the positions of the YSR peaks in the STM measurement, while spatially resolved tunneling probes their local spectral weights. In the single-active-orbital limit, the residue of each isolated YSR pole factorizes into a many-body transition weight and the local probability density of the bath orbital selected by the impurity hybridization. The electron-addition and electron-removal peaks can therefore have different integrated weights while sharing the same normalized spatial profile. This profile retains the momentum dependence of the flat-band projector even at fixed total projected hybridization $\mathcal V$. To derive these results, we introduce the local electron-addition and electron-removal matrix elements between the ground state $|G\rangle$ (with energy $E_G$) and the lowest‑lying excited many‑body state $|m\rangle$ (with energy $E_m$) with opposite parity.

At zero temperature, the squared moduli of
$\mathcal{U}_{i\alpha\sigma}^{mG} = \langle m | c_{i\alpha\sigma}^{\dagger} | G \rangle$ and
$\mathcal{V}_{i\alpha\sigma}^{mG} = \langle m | c_{i\alpha\sigma} | G \rangle$ give the local electron-addition
and electron-removal spectral weights at
$\omega=+(E_m-E_G)$ and $\omega=-(E_m-E_G)$, respectively. The local spectral function then takes the Lehmann form
\begin{equation}
	\begin{aligned}
		A_{i\alpha}(\omega)
		&= \sum_{m\sigma} \big|\mathcal{U}_{i\alpha\sigma}^{mG}\big|^2 \,\delta[\omega - (E_m - E_G)] \\
		&\quad+ \sum_{m\sigma} \big|\mathcal{V}_{i\alpha\sigma}^{mG}\big|^2 \,\delta[\omega + (E_m - E_G)].
		\label{eq:Lehmann}
	\end{aligned}
\end{equation}

For the active Hamiltonian of Eq.~\eqref{eq:Hamact}, the residues of the lowest YSR poles follow directly from the singlet and doublet eigenstates. The contribution of the active orbital to the local tunneling spectrum is determined by its amplitude on the probed site. As shown in Appendix~\ref{sec:appendix3}, within the target
flat band subspace, the local physical electron annihilation operator on orbital $\alpha$ in unit cell $i$ can be decomposed as 
\begin{equation}
	c_{i\alpha\sigma}
	= \Phi_\alpha(\mathbf R_i) f_\sigma
	+ \sum_l \Psi_{l,\alpha}(\mathbf R_i) g_{l \sigma},
	\label{eq:phyElectron}
\end{equation}
where $f_\sigma$ still denotes the impurity-coupled active orbital, $g_{l \sigma}$ corresponds to the dark orbitals, and $\Phi_\alpha(\mathbf R_i)$ is given by
\begin{equation}
	\Phi_\alpha(\mathbf R_i)
	= \frac{1}{\mathcal V\sqrt N}
	\sum_{\mathbf k} e^{i\mathbf k\cdot\mathbf R_i} V_{\mathbf k}^{*}
	\chi_{\mathbf k\alpha} .
	\label{eq:active_orbital_amplitude}
\end{equation}
One can readily verify that the active-orbital annihilation operator can equivalently be expressed in the local orbital basis as
$f_\sigma=\sum_{i,\alpha}\Phi_\alpha^*(\mathbf R_i)
c_{i\alpha\sigma}$.
Its Hermitian conjugate is therefore
$f_\sigma^\dagger=\sum_{i,\alpha}\Phi_\alpha(\mathbf R_i)
c_{i\alpha\sigma}^\dagger$, which identifies
$\Phi_\alpha(\mathbf R_i)$ as the real-space wave function
of the normalized active bath orbital.
The normalization
$\sum_{i,\alpha}|\Phi_\alpha(\mathbf R_i)|^2=1$
implies that $|\Phi_\alpha(\mathbf R_i)|^2$
is the probability weight of this orbital on site
$(i,\alpha)$.

Based on Eq.~\eqref{eq:phyElectron}, we can further evaluate $A_{i\alpha}(\omega)$ as (see the derivation in Appendix~\ref{sec:appendix4})
\begin{equation}
	\begin{aligned}
		A_{i\alpha}(\omega)
		&=  A_{i\alpha}^+\,\delta(\omega-\Omega_{\mathrm{YSR}})
		+ A_{i\alpha}^-\,\delta(\omega+\Omega_{\mathrm{YSR}}),
		\label{eq:YSR_Lehmann}
	\end{aligned}
\end{equation}
with $ A_{i\alpha}^{\pm} =  |\Phi_\alpha(\mathbf R_i)|^2 A_f^{\pm}$. Therefore, we can also write $A_{i\alpha}(\omega) =  |\Phi_\alpha(\mathbf R_i)|^2 A_f(\omega)$, with $A_f(\omega)= A_f^+\,\delta(\omega-\Omega_{\mathrm{YSR}})
+ A_f^-\,\delta(\omega+\Omega_{\mathrm{YSR}})$. Here, we have denoted the spin-summed electron-addition and electron-removal residues of the active orbital by $A_f^+$ and $A_f^-$, respectively.

For a doublet ground state, electron addition selects the empty component of the active orbital, with amplitude $u_f$, while electron removal selects its doubly occupied component, with amplitude $v_f$. For a singlet ground state, the active orbital is singly occupied, and addition and removal probe the doubly occupied and empty components of the final doublet, respectively. Evaluating the matrix elements gives
\begin{equation}
	\bigl(A_f^+,A_f^-\bigr) =
	\begin{cases}
		\frac{1}{2}\bigl(u_f^2,v_f^2\bigr),
		& \text{doublet ground state},\\[3pt]
		\bigl(v_f^2,u_f^2\bigr),
		& \text{singlet ground state}.
	\end{cases}
	\label{eq:ysr_active_residues}
\end{equation}
The factor of $1/2$ on the doublet side follows from averaging over the two initial spin states, whereas on the singlet side both members of the final doublet contribute to the spectral weight. Note that the initial and final states share the same dark-sector ground state for the isolated singlet--doublet transition. The dark-orbital operators therefore have vanishing matrix elements between these states.  In Fig.~\ref{fig:STM}(b), we depicted‌ the zero-temperature spectral function $A_f(\omega)$ of the active bath orbital under impurity particle-hole symmetry, which shows the evolution of the subgap YSR spectral branches across the singlet-doublet transition. Away from the critical coupling $\mathcal V_c$, the electron-addition and electron-removal branches occur at $\omega=\pm\Omega_{\mathrm{YSR}}$, while the two branches move toward zero energy as the coupling approaches $\mathcal V_c$. The zero-energy crossing marks a quantum phase transition accompanied by a change in total fermion parity.

As $ A_{i\alpha}^{\pm} \propto  |\Phi_\alpha(\mathbf R_i)|^2$, the two bias polarities in STM measurement probe the same spatial profile, with their respective integrated weights set by the many-body matrix elements in Eq.~\eqref{eq:ysr_active_residues}. We can introduce the quadratic spread~\cite{PhysRevB.56.12847}  $\mathcal{Q}_s =  \sum_{i,\alpha} |\mathbf R_i-\overline{\mathbf R}|^2
|\Phi_\alpha(\mathbf R_i)|^2$ to quantify the spatial extent of the YSR spectral weight about its centroid $\overline{\mathbf R} =  \sum_{i,\alpha} \mathbf R_i |\Phi_\alpha(\mathbf R_i)|^2$. Its square root, $\xi_{\mathrm{YSR}}=\sqrt{\mathcal{Q}_s}$, defines the corresponding root-mean-square radius. Within the present effective model, this spatial extent coincides with that of the impurity-coupled active bath orbital, owing to the factorization of the local YSR pole residues. Moreover, the quadratic spread can be further decomposed as 
\begin{align}
	\mathcal{Q}_s&=
	\langle \rho_{\mathbf k}\,\operatorname{tr}g_{\mathbf k}\rangle_{\mathrm{BZ}}
	+	\left\langle
	|\nabla_{\mathbf k}\sqrt{\rho_{\mathbf k}}|^2
	\right\rangle_{\mathrm{BZ}}
	\nonumber\\ 	
	&\quad+\left\langle \rho_{\mathbf k} |{\mathbf b}_{\mathbf k} -\bar{\mathbf R}|^2
	\right\rangle_{\mathrm{BZ}},
	\label{eq:spread_geometric_scalar}
\end{align}
where $\rho_{\mathbf k} =\frac{ N\,|V_{\mathbf k}|^2}{\mathcal{V}^2}$, $g_{\mathbf k,\mu\nu} =\frac12\operatorname{Re}\operatorname{Tr}
\left[ (\partial_\mu \mathcal{P}_{\mathbf k})(\partial_\nu \mathcal{P}_{\mathbf k}) \right]$ is the quantum metric, and $\langle\cdots\rangle_{\mathrm{BZ}}$ denotes the normalized Brillouin-zone average. We have also introduced $b_{{\mathbf k},\mu} = \mathcal{A}_{{\mathbf k},\mu} -\partial_\mu\theta_{\mathbf k}$ with the Berry connection $ \mathcal{A}_{{\mathbf k},\mu} = i\langle\chi_{\mathbf k}| \partial_\mu\chi_{\mathbf k}\rangle$ and $\theta_{\mathbf k}=\arg V_{\mathbf k}^*$. This decomposition concerns the impurity-selected wave packet, as in the flat-band screening problem~\cite{YangLaw2026}; its interpretation here is the spatial distribution of a many-body YSR transition. The detailed derivation of Eq.~\eqref{eq:spread_geometric_scalar} can be found in Appendix~\ref{sec:appendix5}.

\begin{figure}[b]
	\centering
	\includegraphics[width=8.2cm]{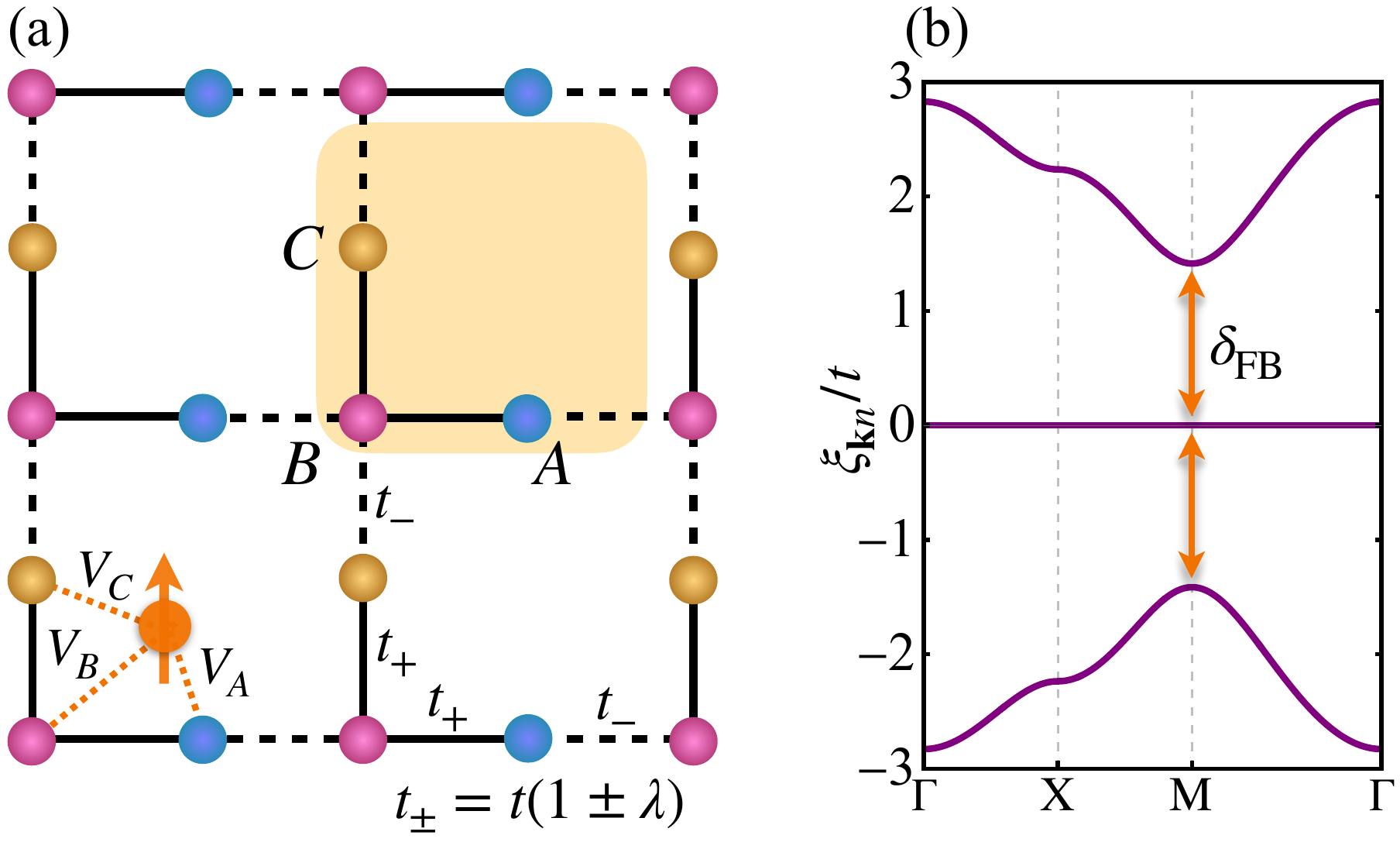}
	\caption{(a) Lieb lattice with the three sublattices labeled by $A,B,C$, and the unit cell is shown by the light yellow region. The intra-cell hopping $t_{+} = t(1+\lambda)$ is represented by the thick black lines, while the inter-cell hopping $t_{-} =  t(1-\lambda)$ is represented by the black dashed lines. $\lambda \in (0,1)$ is the dimensionless dimerization parameter. The orange symbol denotes the magnetic impurity electron, which hybridizes to every sublattice in the reference unit cell with the bare hybridization strength $V_{i \alpha}$, where $\alpha = A, B, C$.  (b) Normal-state band structure of the dimerized Lieb lattice. The middle  flat band is isolated from dispersive bands with a large band gap $\delta_{\mathrm{FB}}$. Here we have adopted $\lambda = 0.5$.} 
	\label{fig:LiebLattice}
\end{figure}

We can also introduce the cell-resolved profile as $p(\mathbf R_i)=\sum_\alpha|\Phi_\alpha(\mathbf R_i)|^2$, which satisfies $\sum_i p(\mathbf R_i)=1$. Actually, $p(\mathbf R_i)$ is the fraction of the integrated YSR pole weight carried by unit cell $i$. If the singlet-doublet transition is driven by varying the overall hybridization amplitude at fixed flat-band projector and fixed hybridization profile, the same $p(\mathbf R_i)$ is obtained on both sides of the transition, even though the pole energy and the electron-addition and electron-removal residues change.  At fixed impurity parameters and projected hybridization $\mathcal V$, two flat bands could have the same YSR excitation energy while exhibiting different spatial profiles of the tunneling residue. For a given local impurity source orbital, either bias polarity yields the same normalized profile and hence the same spread tensor. The spatial moments of $p(\mathbf R_i)$ therefore probe the extent and anisotropy of the bath orbital selected by the impurity.

In the following section, we examine how lattice symmetry simplifies this orbital sum in a two-dimensional dimerized Lieb lattice and how the cell-resolved YSR spatial profile evolves with dimerization at fixed excitation energy. This analysis clarifies which aspects of the underlying quantum geometry can be inferred from a single impurity configuration.

\section{Application to the Lieb lattice model}
\label{sec:lieb_lattice}

We now apply the preceding results to a two-dimensional dimerized Lieb lattice with three sublattices $A,B$ and $C$, as shown in Fig.~\ref{fig:LiebLattice}(a). The normal-state Hamiltonian in the momentum space is expressed by
\begin{equation}
	h_{\mathbf{k}} =
	\begin{pmatrix}
		0 & A_{\mathbf{k}}^{*} & 0 \\
		A_{\mathbf{k}} & 0 & B_{\mathbf{k}} \\
		0 & B_{\mathbf{k}}^{*} & 0
	\end{pmatrix},
	\label{eq:hamLieb}
\end{equation}
with $A_{\mathbf{k}} = t_{+} + t_{-}e^{-ik_x a}$, $B_{\mathbf{k}} = t_{+} + t_{-}e^{-ik_y a}$, and $a$ being the Bravais-lattice constant. The intra-cell and inter-cell hoppings are respectively represented by $t_{\pm} = t(1 \pm \lambda)$, resulting in the dimerization of the lattice. Here, $0<\lambda<1$ is the dimensionless dimerization parameter. Diagonalization of the Hamiltonian Eq.~\eqref{eq:hamLieb} gives rise to the energy bands depicted in Fig.~\ref{fig:LiebLattice}(b). An energy gap  $\delta_{\mathrm{FB}}/t = 2\sqrt{2}\lambda$ opens between the flat band and other dispersive bands, which is proportional to $\lambda$. In the superconducting state, the pairing term is also diagonal in the orbital sector due to the introduction of uniform pairing in this work. The normalized flat-band eigenvector can be chosen to  $|\chi_{\mathbf k}\rangle =\frac{1}{S_{\mathbf k}} (B_{\mathbf k},0,-A_{\mathbf k})^T$, with $S_{\mathbf k}=\sqrt{|A_{\mathbf k}|^2+|B_{\mathbf k}|^2}$. In particular, the flat band has no weight on sublattice $B$.

The impurity hybridizes with the three orbitals of a reference unit cell through the amplitudes $\mathbf V=(V_A,V_B,V_C)$. This specifies a local orbital coupling pattern; it does not assume equal coupling to every site surrounding a geometric plaquette center. At fixed bare norm, we parameterize these amplitudes as $\mathbf V= V_{\mathrm{tot}}(\sin\theta\cos\phi,\sin\theta\sin\phi,\cos\theta)$, with $\theta \in [0,\pi]$,  $\phi \in [0,2\pi]$, and $V_{\mathrm{tot}} = \sqrt{V_A^2+V_B^2+V_C^2}$. The real amplitudes preserve the time-reversal-compatible hybridization structure assumed in the active-orbital reduction. Consequently, $V_B$ contributes to the bare norm but not to the target-band hybridization. A impurity source coupled only to sublattice $B$ is therefore dark within the flat-band projection, although it can couple to the dispersive bands in the full lattice model.

\begin{figure}[t]
	\centering
	\includegraphics[width=8.6cm]{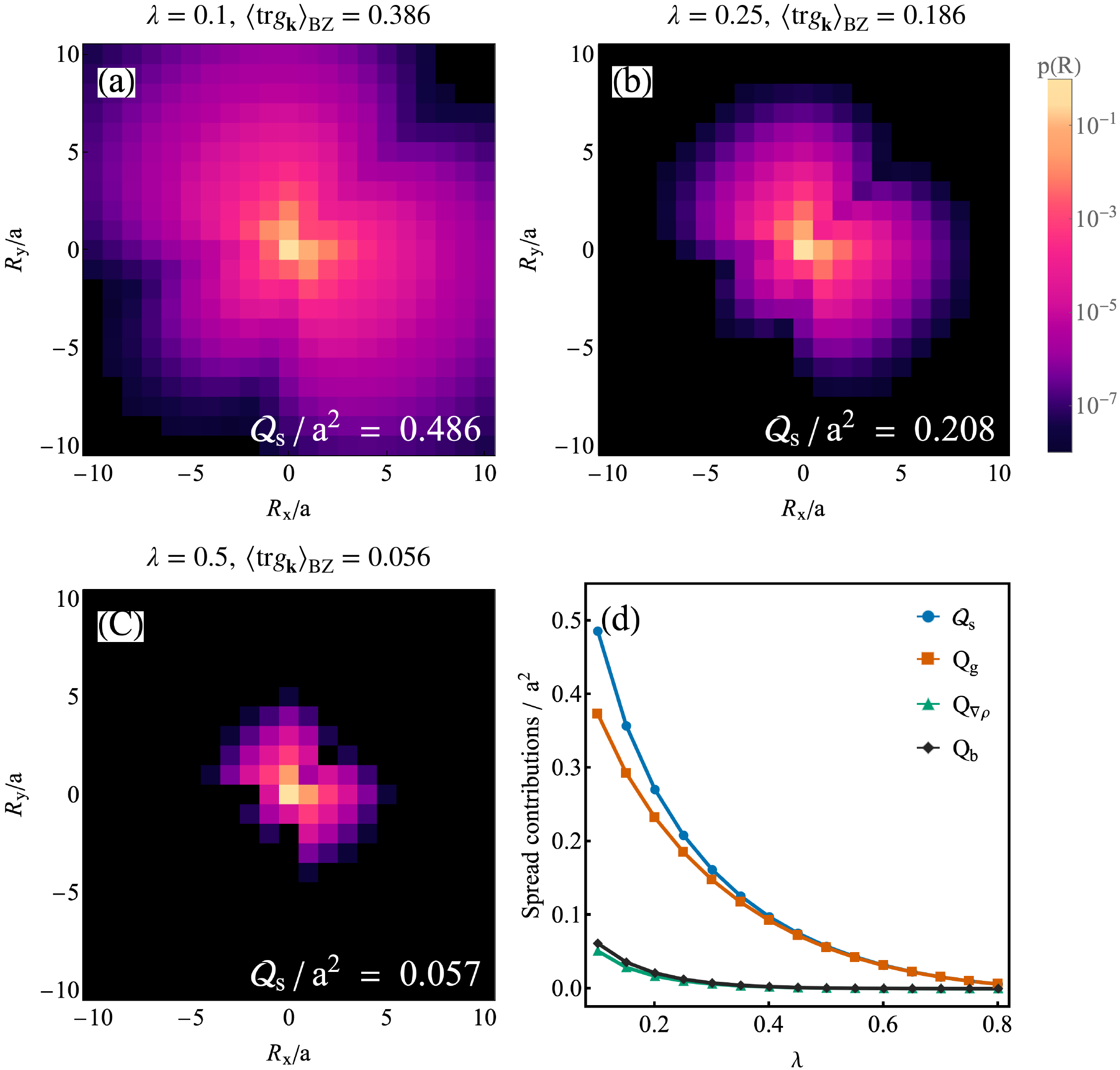}
	\caption{Dimerization dependence for the opposite-sign channel
		$\mathbf V=V_{\mathrm{tot}}(1,0,-1)/\sqrt{2}$.
		(a-c)  Normalized cell-resolved YSR spectral weight $p(\mathbf R_i)$
		for $\lambda=0.1$, $0.25$ and $0.5$, respectively, with a common logarithmic	color scale. The titles give the unweighted Brillouin-zone average $\langle\operatorname{tr}g_{\mathbf k}\rangle_{\mathrm{BZ}}$ in units of $a^2$, and the annotations give the quadratic spread  $\mathcal Q_s/a^2$. (d) The three decomposition  terms in Eq.~\eqref{eq:spread_geometric_scalar} 	and their sum $\mathcal Q_s/a^2$. Filled symbols are numerical results at several	values of $\lambda$, and the connecting lines guide the eye.}
	\label{fig:QMdepend}
\end{figure}

\subsection{Quantum geometric contribution of the spatial spectral weight}
For the unit-cell convention used in Fig.~\ref{fig:LiebLattice}(a), the trace of the flat-band quantum metric takes the simple form
\begin{equation}
	\begin{aligned}
	\operatorname{tr}g_{\mathbf k}
	&=\frac{
		a^2(1-\lambda)^2
	}{4(1+\lambda^2)+2(1-\lambda^2)
		[\cos(k_xa)+\cos(k_ya)]	}.
	\label{eq:lieb_metric_trace}
\end{aligned}
\end{equation}
The overall hopping scale $t$ cancels from this expression. Thus the Bloch-state geometry can be tuned through the dimensionless dimerization parameter $\lambda$ without changing the bandwidth of the target band, which remains exactly zero.

The following calculations concern the projected effective Hamiltonian of Eq.~\eqref{eq:Hamact}. Its application to a microscopic lattice requires the energy-scale separation specified in Sec.~\ref{sec:FBProjection}, together with perturbative hybridization to the eliminated sectors. In particular, destructive interference can make $\mathcal V$ small without making every bare hybridization amplitude small. The validity of the projection must therefore be assessed separately from the normalized spatial profiles calculated below.

We first consider the opposite-sign channel $\mathbf V=V_{\mathrm{tot}}(1,0,-1)/\sqrt{2}$, which corresponds to $(\theta,\phi)=(3\pi/4,0)$. The same normalized profile is obtained for any additional $B$-orbital amplitude, provided the ratio $V_A/V_C=-1$ is unchanged. Fig.~\ref{fig:QMdepend} shows that increasing dimerization
concentrates the spectral weight near the source cell. For $\lambda=0.1$, $0.25$, and $0.5$, respectively, we obtain the unweighted bath quantity $\langle\operatorname{tr}g_{\mathbf k}\rangle_{\mathrm{BZ}}/{a^2}\simeq0.386, 0.186,0.056$, whereas the corresponding quadratic spreads are ${\mathcal Q_s}/{a^2} \simeq 0.486,0.208,0.057$. The decrease of $\mathcal Q_s$ reflects a reduction of the root-mean-square extent $\xi_{\mathrm{YSR}}$ of the YSR spectral weight. To identify the origin of this behavior, we evaluate the three contributions in Eq.~\eqref{eq:spread_geometric_scalar} separately as $Q_g=\langle\rho_{\mathbf k}\operatorname{tr}g_{\mathbf k} \rangle_{\mathrm{BZ}}$, $Q_{\nabla\rho} =\langle|\nabla_{\mathbf k}\sqrt{\rho_{\mathbf k}}|^2\rangle_{\mathrm{BZ}}$, and $Q_b=\langle\rho_{\mathbf k}|\mathbf b_{\mathbf k} -\bar{\mathbf R}|^2\rangle_{\mathrm{BZ}}$, then the quadratic spread is $\mathcal Q_s=Q_g+Q_{\nabla\rho}+Q_b$. As shown in Fig.~\ref{fig:QMdepend}(d), the weighted metric contribution dominates for this configuration, but the other terms remain finite.
Moreover, $Q_g$ is a hybridization-weighted average and need not equal the unweighted bath quantity  $\langle\operatorname{tr}g_{\mathbf k}\rangle_{\mathrm{BZ}}$.
The general bound is $\mathcal Q_s\geq Q_g$, due to the non-negativity of the other two terms.

\begin{figure}[t]
	\centering
	\includegraphics[width=8.6cm]{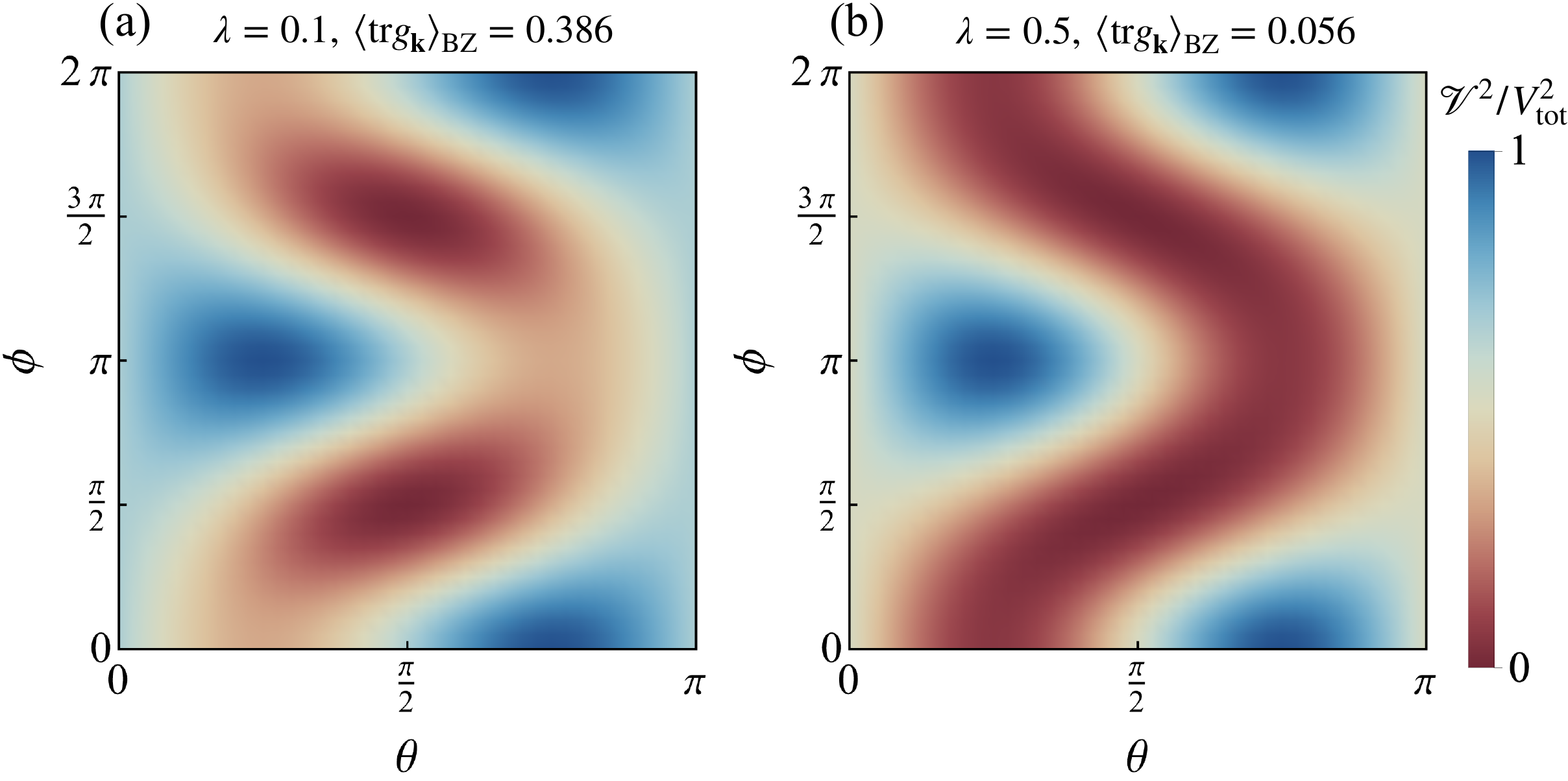}
	\caption{Dependence of the projected hybridization strength on the impurity coupling configuration in a dimerized Lieb lattice. The color maps show the dimensionless projected hybridization weight $\mathcal V^2/V_{\mathrm{tot}}^2$ as a function of $\theta$ and $\phi$	for (a) $\lambda=0.1$ and (b) $\lambda=0.5$. The corresponding Brillouin-zone-averaged traces of the flat-band quantum metric, expressed in units of $a^2$, are indicated above the panels. Within each panel, the flat-band projector and quantum metric remain unchanged. The angular dependence therefore only reflects changes in the flat-band hybridization weight of the impurity-coupled local orbital combination.}
	\label{fig:ProjectedV}
\end{figure}

\begin{figure*}[t]
	\centering
	\includegraphics[width=17cm]{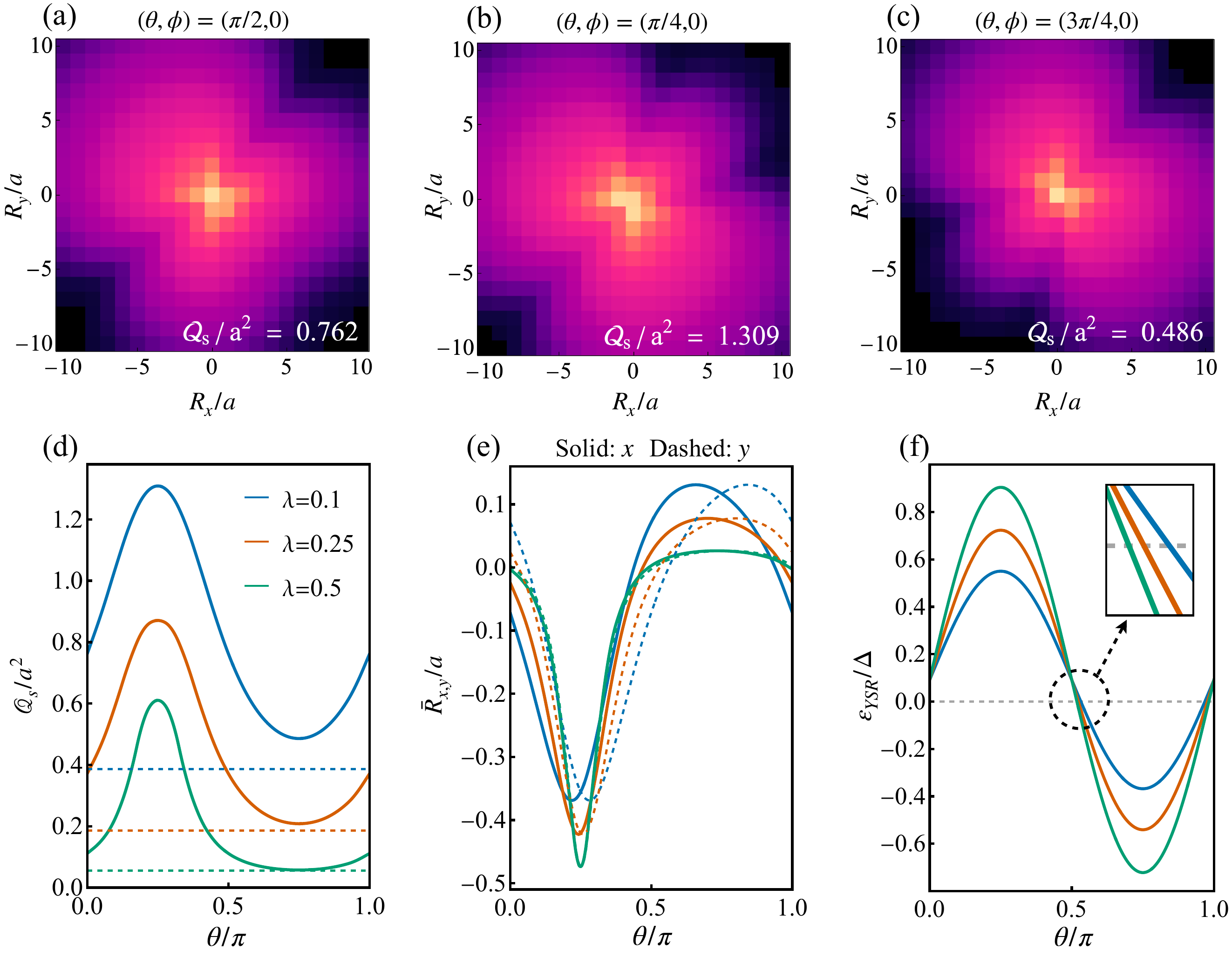}
	\caption{Dependence of the YSR spatial profile and the singlet--doublet
		transition on the impurity hybridization in a dimerized Lieb lattice.  (a)-(c) Normalized cell-resolved YSR spectral weight $p(\mathbf R_i)$ at dimerization $\lambda=0.1$ for the $\theta=\pi/2$ (only $V_A$), $\theta=\pi/4$ ( $V_A=V_C$), and $\theta=3\pi/4$ ( $V_A=-V_C$) hybridization channels,	respectively. All three maps use the same logarithmic color scale as in Fig.~\ref{fig:QMdepend}. The quadratic spread
		$\mathcal{Q}_s=\sum_{i}|\mathbf R_i-\bar{\mathbf R}|^2p(\mathbf R_i)$
		is given in each panel in units of the squared lattice constant
		$a^2$. (d) $\mathcal{Q}_s$ as a function of the hybridization angle $\theta$ for three dimerizations. Dotted lines indicate the corresponding
		Brillouin-zone averages of the trace of the quantum metric $\langle\operatorname{tr}g_{\mathbf k}\rangle_{\mathrm{BZ}}/{a^2}$, evaluated in the same unit-cell convention. (e) Centroid coordinates
		$\bar R_x$ (solid) and $\bar R_y$ (dashed), measured from the source cell. (f) Signed YSR energy $\varepsilon_{\mathrm{YSR}}$ at $\epsilon_d=-U/2$ and $\Delta/U=10^{-3}$.	The bare hybridization magnitude is held fixed at $V_{\mathrm{tot}}/U=0.0174$ as $\theta$ varies, so orbital interference changes the projected hybridization strength. Positive and negative values correspond to doublet and singlet ground  states, respectively. Colors in (d)-(f) denote the same dimerizations listed in (d).}
	\label{fig:YSRSpatialProfile}
\end{figure*}

\subsection{Orbital interference with fixed quantum geometry}
To uncover the effect of the bare coupling configuration $\mathbf{V}$, we first consider projected hybridization strength $\mathcal V^2$. In the angular parameterization, we have 
\begin{equation}
	\frac{\mathcal V^2}{V_{\mathrm{tot}}^2} =	\frac{1}{2}	\left(\sin^2\theta\cos^2\phi+\cos^2\theta \right)-m_\lambda\sin(2\theta)\cos\phi,
	\label{eq:lieb_weight_sphere}
\end{equation}
with $m_\lambda= \left\langle {\operatorname{Re}(A_{\mathbf k}^{*}B_{\mathbf k})}/{S_{\mathbf k}^{2}} \right\rangle_{\mathrm{BZ}} > 0$. This expression determines the angular dependence examined
in Figs.~\ref{fig:ProjectedV}(a) and (b), for $\lambda=0.1$ and $0.5$, respectively. At fixed dimerization in each angular map, the flat-band projector and quantum metric remain unchanged throughout the angular scan. The variation of $\mathcal{V}^2/V_{\mathrm{tot}}^2$ therefore only reflects changes in the flat-band hybridization weight of the impurity-coupled local orbital combination.

To compare this orbital interference with the spatial response, we now restrict the bare coupling  to the $V_A$--$V_C$ plane as $V_B$ has no contribution. In the following calculation, we fix $\phi = 0$ and only vary $\theta \in [0,\pi]$.  Along this path, one has ${\mathcal V^2(\theta)}/{V_{\mathrm{tot}}^2} = 1/2-m_\lambda\sin(2\theta)$. Thus the same-sign combination at $\theta=\pi/4$ has reduced projected hybridization weight, whereas the opposite-sign combination at $\theta=3\pi/4$ has enhanced projected hybridization weight. At the same dimerization parameter $\lambda=0.1$, Figs.~\ref{fig:YSRSpatialProfile}(a)--(c) compare $\theta=\pi/2$ (only $V_A$), $\theta=\pi/4$ ( $V_A=V_C$), and $\theta=3\pi/4$ ( $V_A=-V_C$) hybridization channels, respectively. Their quadratic spreads are ${(\mathcal Q_s^{A}, \mathcal Q_s^{A+C}, \mathcal Q_s^{A-C})}/{a^2}	\simeq (0.762, 1.309, 0.486)$, although all three configurations share the same quantum metric $\langle\operatorname{tr}g_{\mathbf k}\rangle_{\mathrm{BZ}}/a^2\simeq0.386$. The corresponding projected hybridization weights $\mathcal{V}^2/V_{\mathrm{tot}}^2$ are $0.5$, $0.247$, and $0.753$, respectively. Thus the impurity source with the smallest projected hybridization weight among these three channels has the largest normalized spatial spread. For the $V_A=V_C$ channel, besides the quantum metric contribution, the momentum dependence of the hybridization also supplies a substantial additional contribution $Q_{\nabla\rho}/a^2\simeq0.781$ for the quadratic spread at $\lambda=0.1$. The continuous scans along $\theta \in [0,\pi]$ in Fig.~\ref{fig:YSRSpatialProfile}(d) also indicate that the spatial extent cannot be determined from the unweighted metric average alone. Moreover, Fig.~\ref{fig:YSRSpatialProfile}(e) shows that changing the orbital interference also changes the centroid of the spatial spectral weight. The central moment $\mathcal Q_s$ removes this displacement and measures the spread about the actual centroid, rather than the second moment about the arbitrarily chosen source cell. Both the displacement and the remaining spread depend on the impurity-selected orbital.

\subsection{Interference-controlled singlet--doublet transition}

At fixed bare magnitude $V_{\mathrm{tot}}$, the angle $\theta$ dependence changes the effective couplings $J_f$, $W_f$, and $Z_f$, all of which are proportional to $\mathcal V^2$. Under impurity particle-hole symmetry, $\epsilon_d=-U/2$, the potential-scattering coefficient vanishes and
\begin{equation}
	J_f=\frac{8U\mathcal V^2}{U^2-4\Delta^2},
	\qquad
	Z_f=-\frac{4\Delta\mathcal V^2}{U^2-4\Delta^2}.
	\label{eq:lieb_ph_couplings}
\end{equation}

For $\Delta>0$ and $\Delta_f>0$, as in the parameter range considered here, the signed YSR energy can be expressed by
\begin{equation}
	\frac{\varepsilon_{\mathrm{YSR}}(\theta)}{\Delta}
	= 1-\kappa
	\left[	\frac12-m_\lambda\sin(2\theta)	\right],
	\label{eq:lieb_angular_signed_energy}
\end{equation}
with $\kappa=
\frac{(6U+4\Delta)V_{\mathrm{tot}}^2}
{\Delta(U^2-4\Delta^2)}$. A change of the orbital coupling pattern can therefore drive a parity transition without changing the bare hybridization norm. The term proportional to $4\Delta$ includes the anomalous scattering correction $Z_f$. The curves in Fig.~\ref{fig:YSRSpatialProfile}(f) are evaluated from Eq.~\eqref{eq:lieb_angular_signed_energy} at $\Delta/U=10^{-3}$ and $V_{\mathrm{tot}}/U=0.0174$. Positive and negative values identify doublet and singlet
ground states, respectively. Eq.~\eqref{eq:lieb_angular_signed_energy} makes the underlying competition explicit. The same-sign channel weakens the projected hybridization weight and therefore reduces the antiferromagnetic exchange energy gained by the singlet. The opposite-sign channel enhances the projected hybridization weight and can stabilize the impurity-bath singlet. The angular dependence of the phase boundary should not be interpreted as a direct measurement of the quantum metric.

\section{Discussion}\label{sec:discussion}
In summary, we have studied the many-body YSR excitations of a quantum spin-$1/2$ impurity coupled to an isolated superconducting flat band. The superconducting Schrieffer--Wolff transformation and subsequent band projection yield an interacting active-orbital Hamiltonian containing antiferromagnetic exchange, potential
scattering, and anomalous scattering. Within this effective description, the excitation energies depend on the total projected hybridization strength, whereas the spatially resolved pole residues retain the momentum dependence of the impurity-selected Bloch wave packet. The resulting quadratic spread contains a hybridization-weighted quantum-metric contribution together with amplitude-gradient and phase-dependent contributions. The Lieb-lattice example demonstrates that orbital interference can modify both the spatial profile and the critical bare hybridization without changing the bath quantum metric. These results distinguish the orbital overlap controlling
the many-body spectrum from the geometric information contained in its spatial spectral weights.

We next consider a weak residual dispersion of the target band to assess the robustness of our results beyond the strictly flat-band limit.  A small residual bandwidth could couple the impurity-selected active orbital to the otherwise decoupled dark sector~\cite{YangLaw2026}. For a fixed band projector and uniform pairing, a smooth dispersion generated by short-range hopping can be treated perturbatively when its bandwidth $W_B\ll |\Delta|$ and the YSR excitation remains sufficiently
separated from the bath excitation threshold. Residual dispersion shifts the singlet--doublet boundary and modifies the spatial tunneling weights, but does not turn the crossing into an avoided crossing, since the competing states have opposite fermion parity. The common normalized spatial profile at positive and negative bias is no longer generally exact, because active--dark mixing modifies the electron-addition and electron-removal amplitudes. Nevertheless, the strictly
flat-band solution remains a controlled starting point for understanding the interplay between impurity screening and the geometry of the spatial spectral weight. A small bandwidth therefore preserves the parity-changing transition while introducing corrections to the exact separation between the active-sector dynamics and its spatial profile.

Finally, a complementary real-space interpretation of the extended spatial spectrum follows from compact localized states (CLSs), whenever they span the target flat band. The impurity-selected active orbital is the normalized projection of the hybridization source, rather than an independently chosen CLS. Because overlapping CLSs are generally nonorthogonal, this projection involves their overlap matrix and can produce a superposition extending over many unit cells, even for a local source. The existence of compact eigenstates in the bath therefore does not imply a compact YSR spectral profile. Conversely, if the impurity source is chosen to coincide with a CLS, the active orbital retains its finite support, and the isolated YSR transition carries spectral weight only within that support. Such confinement arises from destructive interference and does not require a vanishing quantum metric or quadratic spread. This perspective identifies the impurity-dependent interference among overlapping CLSs as the real-space counterpart of the hybridization-weighted Bloch wave packet governing the YSR spatial profile.

\section*{Acknowledgments}
X. L. acknowledges the support of the Innovation Program for Quantum Science and Technology (Grant No. 2021ZD0302700), the National Natural Science Foundation of China (NSFC) (Grant No. 12074133), the Shanghai Science and Technology Innovation Action Plan (Grant  No. 24LZ1400800) and the Project supported by Cultivation Project of Shanghai Research Center for Quantum Sciences (Grant No. LZPY2024).

\emph{Note added.}--- During the final preparation of this manuscript, we became aware of a recent preprint~\cite{CardosoMesarosSimon2026} exploring the connection between quantum geometry and YSR-state localization in flat-band superconductors using a one-body magnetic-adatom model within the BdG framework. Some of its conclusions are consistent with our findings, while our starting point and methodology are more essential for the many-body quantum impurity physics.\\


\section*{Data Availability}
There are no publicly available research data or software supporting this manuscript. Requests for further information or data should be sent to the authors.

\appendix
\section{Schrieffer-Wolff  transformation}\label{sec:appendix1}
For the Schrieffer-Wolff transformation, we should find a unitary transformation $\mathcal{U}=e^{\mathcal{S}}$ to eliminate the hybridization interaction Eq.~\eqref{eq:HamVBogo} to linear order in $V_{\mathbf{k}n}$. The unitarity requirement  $\mathcal{U}^{-1}=\mathcal{U}^{\dagger}$ implies that the generator $\mathcal{S}^{\dagger}=-\mathcal{S}$. The transformed Hamiltonian can  be expressed as
\begin{equation}
	\begin{aligned}
	\mathcal{H}_{\mathcal{U}}&=\mathcal{U}\mathcal{H}\mathcal{U}^{\dagger}=e^{\mathcal{S}}\mathcal{H}e^{-\mathcal{S}}\\
	&=\mathcal{H}+[\mathcal{S},\mathcal{H}]
	+\frac{1}{2}\bigl[\mathcal{S},[\mathcal{S},\mathcal{H}]\bigr]
	+\cdots
	\end{aligned}
\end{equation}

The single impurity Anderson model in a superconductor is written as $\mathcal{H}=\mathcal{H}_{0}+\mathcal{H}_{V}$  in terms of the Bogoliubov quasiparticles, with $\mathcal{H}_{V}$ given by Eq.~\eqref{eq:HamVBogo}. The generator $\mathcal{S}$ of the canonical transformation should be chosen to satisfy
\begin{equation}
	[\mathcal{H}_{0},\mathcal{S}]
	=\mathcal{H}_{V}.
\end{equation}
Then the transformed Hamiltonian can be rewritten as
\begin{equation}
		\begin{aligned}
		\mathcal{H}_{\mathcal{U}}&=\mathcal{H}_{0}
		+\frac{1}{2}[\mathcal{S},\mathcal{H}_{V}]
		+\frac{1}{3}\bigl[\mathcal{S},[\mathcal{S},\mathcal{H}_{V}]\bigr]
		+\cdots\\
		&=\mathcal{H}_{0}
		+\frac{1}{2}[\mathcal{S},\mathcal{H}_{V}] + \mathcal{O}(V_{\mathbf{k}n}^3).
		\end{aligned}
\end{equation}
Thus $\mathcal{H}_{V}$ is eliminated to linear order. The desired generator of the Schrieffer-Wolff transformation in a superconductor is found to be given by the expression
\begin{widetext}
	\begin{equation}
		\begin{aligned}
			\mathcal{S}=&\sum_{\mathbf{k} n}V_{\mathbf{k} n}^*\Bigg\{
			\left(\frac{1-n_{d \downarrow}}{\mathcal{E}_{\mathbf{k} n}-\epsilon_{d}}+\frac{n_{d \downarrow}}{\mathcal{E}_{\mathbf{k} n}-\epsilon_{d}-U}\right)u_{\mathbf{k}n}\alpha_{\mathbf{k}n}^{\dagger}d_{\uparrow}
			+ \left(\frac{1-n_{d \downarrow}}{\mathcal{E}_{-\mathbf{k} n}+\epsilon_{d}}+\frac{n_{d \downarrow}}{\mathcal{E}_{-\mathbf{k} n}+\epsilon_{d}+U}\right)v_{\mathbf{k}n}\beta_{-\mathbf{k}n}d_{\uparrow}\\
			&+\left(\frac{1-n_{d \uparrow}}{\mathcal{E}_{\mathbf{k} n}-\epsilon_{d}}+\frac{n_{d \uparrow}}{\mathcal{E}_{\mathbf{k} n}-\epsilon_{d}-U}\right)u_{\mathbf{k}n}\beta_{\mathbf{k}n}^{\dagger}d_{\downarrow}
			- \left(\frac{1-n_{d \uparrow}}{\mathcal{E}_{-\mathbf{k} n}+\epsilon_{d}}+\frac{n_{d \uparrow}}{\mathcal{E}_{-\mathbf{k} n}+\epsilon_{d}+U}\right)v_{\mathbf{k}n}\alpha_{-\mathbf{k}n}d_{\downarrow}
			\Bigg\}-\mathrm{h.c.},
		\end{aligned}
	\end{equation}
which can be rewritten in a more compact form as Eq.~\eqref{eq:generator} in the main text. The transformed Hamiltonian can also be written as Eqs.~(\ref{eq:SWHam}-\ref{eq:swHam3}) in the main text up to second order. By defining the two impurity charge channels
\begin{equation}
	E^{+}=\epsilon_{d}+U,\qquad E^{-}=\epsilon_{d},
\end{equation}
we can write the scattering matrix element $W_{\mathbf{k}n\mathbf{k}'n'}^{\eta}$ as

\begin{equation}
		W_{\mathbf{k}n\mathbf{k}'n'}^{\eta}=V_{\mathbf{k'}n'}^{*} V_{\mathbf{k} n}\Bigg[ \frac{u_{\mathbf{k}' n'}^{2}}{\mathcal{E}_{\mathbf{k}' n'}-E^{\eta}}+\frac{u_{\mathbf{k} n}^{2}}{\mathcal{E}_{\mathbf{k}n}-E^{\eta}}
		-\frac{v_{\mathbf{k}'n'}^{2}}{\mathcal{E}_{-\mathbf{k}'n'}+E^{\eta}}-\frac{v_{\mathbf{k} n}^{2}}{\mathcal{E}_{-\mathbf{k} n}+E^{\eta}}
		\Bigg]. \label{eq:Weta}
\end{equation}
Upon projection onto the singly occupied impurity subspace, this term yields both potential scattering and longitudinal spin exchange. The superconducting coherence factors $u_{\mathbf{k}n}^{2}$ and $v_{\mathbf{k}n}^{2}$ weight the electron and hole components of the Bogoliubov quasiparticles, respectively. These components enter the virtual impurity-charge processes with distinct energy denominators.

We can also obtain the  matrix element $Z_{\mathbf{k}n\mathbf{k}'n'}^{\eta}$ as
\begin{equation}
		Z_{\mathbf{k}n\mathbf{k}'n'}^{\eta}=V_{\mathbf{k'}n'}^{*} V_{\mathbf{k} n}\,u_{\mathbf{k} n}v_{\mathbf{k}n}
		\left[\frac{1}{\mathcal{E}_{\mathbf{k} n}-E^{\eta}}+\frac{1}{\mathcal{E}_{-\mathbf{k} n}+E^{\eta}}\right] = V_{\mathbf{k'}n'}^{*} V_{\mathbf{k} n} \frac{\Delta}{\mathcal{E}_{\mathbf{k} n}^2 - (E^{\eta})^2}.
\end{equation}
This coefficient describes impurity-occupation-dependent anomalous scattering in the superconducting bath. It multiplies opposite-spin pair-creation operators, such as $\gamma_{\mathbf{k}'n'\downarrow}^{\dagger}\gamma_{-\mathbf{k}n\uparrow}^{\dagger}$. It contains an explicit factor of $\Delta$ and vanishes in the normal-state limit. Upon projection onto the singly occupied impurity subspace, its spin-independent component contributes to the effective spin-singlet pairing term, whereas its spin-dependent component must be combined with the anomalous spin-flip vertices. This correction to the effective pairing term should be distinguished from a renormalization of the microscopic pairing interaction.

The spin‑exchange interaction coupling constant $J_{\mathbf{k}n\mathbf{k}'n'} = W_{\mathbf{k}n\mathbf{k}'n'}^+ - W_{\mathbf{k}n\mathbf{k}'n'}^-  $ in the superconductor is modified owing to the presence of the coherence factors. We can also write $J_{\mathbf{k}n\mathbf{k}'n'}$ as $J_{\mathbf{k}n\mathbf{k}'n'}=V_{\mathbf{k'}n'}^{*} V_{\mathbf{k} n} \left[j_{\mathbf{k}n } + j_{\mathbf{k}'n'} \right]$, with
\begin{equation}
		j_{\mathbf{k} n}=u_{\mathbf{k} n}^{2} \left[\frac{1}{\mathcal{E}_{\mathbf{k} n}-E_{2}} - \frac{1}{\mathcal{E}_{\mathbf{k} n}+E_{0}}\right]
		- v_{\mathbf{k}n }^{2}\left[\frac{1}{\mathcal{E}_{-\mathbf{k} n}+E_{2}} - \frac{1}{\mathcal{E}_{-\mathbf{k} n}-E_{0}}\right].
\end{equation}

The new term $T_{\mathbf{k}n \mathbf{k}'n'}$ reads $T_{\mathbf{k}n \mathbf{k}'n'}=Z_{\mathbf{k}n \mathbf{k}'n'}^{+}-Z_{\mathbf{k}n \mathbf{k}'n'}^{-}$, and we can write it as
\begin{equation}
	T_{\mathbf{k}n\mathbf{k}'n'} =V_{\mathbf{k'}n'}^{*} V_{\mathbf{k} n} \Delta \left[ \frac{1}{\mathcal{E}_{\mathbf{k} n}^2 - E_2^2} - \frac{1}{\mathcal{E}_{\mathbf{k} n}^2 - E_0^2}\right].
\end{equation}
Upon projection onto the singly occupied impurity subspace, this coefficient describes anomalous spin-exchange processes. The transverse terms couple impurity spin flips to the creation or annihilation of equal-spin bath pairs, through operators such as $S_d^{-}\gamma_{\mathbf{k}'n'\uparrow}^{\dagger}\gamma_{-\mathbf{k}n\uparrow}^{\dagger}$ and $S_d^{+}\gamma_{\mathbf{k}'n'\downarrow}^{\dagger}\gamma_{-\mathbf{k}n\downarrow}^{\dagger}$, together with their Hermitian conjugates. The corresponding longitudinal term originates from the spin-dependent part of the anomalous scattering in Eq.~\eqref{eq:anomalousScattering} and couples $S_d^z$ to the opposite-spin component of the bath spin-triplet pair operator. Together, these terms form a spin-rotation-invariant coupling between the impurity spin and spin-triplet pair operators of the bath.

The two coefficients $K_{\mathbf{k}n \mathbf{k}'n'}$ and $L_{\mathbf{k}n \mathbf{k}'n'}$ are related to the operators $d_{\uparrow}^{\dagger}d_{\downarrow}^{\dagger}$, and $d_{\downarrow}d_{\uparrow}$, which vanish in the impurity single‑occupancy subspace. Thus, we can safely ignore the related terms and do not need to write down the explicit expressions for the two matrix elements.

\section{Projection into the flat band subspace}\label{sec:appendix2}
\subsection{Spin‑exchange interaction }
Within the flat band subspace, from Eq.\eqref{eq:Weta} we can obtain 
\begin{equation}
\begin{aligned}
W_{\mathbf{k}\mathbf{k}'}^{+} = - 2 V_{\mathbf{k}'}^{*}V_{\mathbf{k}} \frac{E_2}{E_2^2-\Delta^2}, \quad
W_{\mathbf{k}\mathbf{k}'}^{-} =  2 V_{\mathbf{k}'}^{*}V_{\mathbf{k}} \frac{E_0}{E_0^2-\Delta^2}.
\end{aligned}
\end{equation}
Thus we have
\begin{equation}
	J_{\mathbf{k}\mathbf{k}'} = W_{\mathbf{k}\mathbf{k}'}^{+} - W_{\mathbf{k}\mathbf{k}'}^{-}
	= -  2 V_{\mathbf{k}'}^{*}V_{\mathbf{k}} \left[\frac{E_{0}}{E_{0}^{2}-\Delta^{2}}+\frac{E_{2}}{E_{2}^{2}-\Delta^{2}}\right]. 
\end{equation}
Further define $\mathcal{V}=\sqrt{\sum_{\mathbf{k} }|V_{\mathbf{k}} |^{2}}$, and $f_{\sigma}=\frac{1}{\mathcal{V}}\sum_{\mathbf{k} }V_{\mathbf{k}} \,\gamma_{\mathbf{k}\sigma}$ as in the main text, we have
	\begin{equation}
		\begin{aligned}
			\mathcal{H}_J &= -\sum_{\mathbf{k} \mathbf{k}'} J_{\mathbf{k} \mathbf{k}'}\,\mathbf{S}_{d}\cdot\mathbf{s}_{\mathbf{k} \mathbf{k}'} = 2 \mathcal{V}^{2} \left[\frac{E_{0}}{E_{0}^{2}-\Delta^{2}}+\frac{E_{2}}{E_{2}^{2}-\Delta^{2}}\right] \mathbf{S}_{d}\cdot \sum_{\sigma\sigma'} \frac{\boldsymbol{\sigma}_{\sigma\sigma'}}{2} \Big( \frac{1}{\mathcal{V}}\sum_{\mathbf{k}'}V_{\mathbf{k}'}^{*} \gamma_{\mathbf{k}'\sigma}^{\dagger} \Big) \Big(\frac{1}{\mathcal{V}}\sum_{\mathbf{k}}V_{\mathbf{k}} \gamma_{\mathbf{k} \sigma'}\Big)\\
			&= J_{f} \mathbf{S}_{d}\cdot \sum_{\sigma\sigma'} \frac{\boldsymbol{\sigma}_{\sigma\sigma'}}{2} 	f_{\sigma}^{\dagger} 	f_{\sigma '} = J_{f}\mathbf{S}_{d}\cdot \mathbf{s}_{f},
		\end{aligned}
	\end{equation}
where $\mathbf{s}_f =\frac{1}{2} \sum_{\sigma \sigma '}  f_{\sigma}^{\dagger}\,\boldsymbol{\sigma}_{\sigma\sigma'}\,f_{\sigma'}$ and $J_{f}= 2\mathcal{V}^{2}\left(\frac{E_{0}}{E_{0}^{2}-\Delta^{2}}+\frac{E_{2}}{E_{2}^{2}-\Delta^{2}}\right)$.

\subsection{Potential scattering}
For scattering normalization, we have 
\begin{equation}
	\begin{aligned}
		W_{\mathbf{k}\mathbf{k}'} = \frac{1}{4}(W_{\mathbf{k}\mathbf{k}'}^{+} + W_{\mathbf{k}\mathbf{k}'}^{-})
		= \frac{V_{\mathbf{k}'}^{*}V_{\mathbf{k}}}{2}\left(\frac{E_{0}}{E_{0}^{2}-\Delta^{2}} - \frac{E_{2}}{E_{2}^{2}-\Delta^{2}}\right),
	\end{aligned}
\end{equation}
and  we can write the potential scattering part as 
\begin{equation}
	\begin{aligned}
		\mathcal{H}_{\mathrm{pot}} =  \frac{\mathcal{V}^2}{2}\left(\frac{E_{0}}{E_{0}^{2}-\Delta^{2}} - \frac{E_{2}}{E_{2}^{2}-\Delta^{2}}\right)\sum_{\sigma} \Big( \frac{1}{\mathcal{V}}\sum_{\mathbf{k}'}V_{\mathbf{k}'}^{*} \gamma_{\mathbf{k}'\sigma}^{\dagger} \Big) \Big(\frac{1}{\mathcal{V}}\sum_{\mathbf{k}}V_{\mathbf{k}} \gamma_{\mathbf{k} \sigma}\Big) = W_f \sum_{\sigma} f^\dagger_{\sigma} f_{\sigma} = W_f n_f,
	\end{aligned}
\end{equation}
with $n_f = \sum_{\sigma} f^\dagger_{\sigma} f_{\sigma} $ and $W_f = \frac{\mathcal{V}^2}{2}\left(\frac{E_{0}}{E_{0}^{2}-\Delta^{2}} - \frac{E_{2}}{E_{2}^{2}-\Delta^{2}}\right)$. The overall factor of $1/2$ depends on the definition of the potential‑scattering operator. Under impurity particle‑hole symmetry, $E_{0}=E_{2}$, we have $W_{f}=0$. If we measure the charge of the active orbital relative to single occupancy, we can further write the potential-scattering term as $\mathcal{H}_{\mathrm{pot}} = W_f(n_f-1)$ by absorbing the additive constant $W_f$ into the energy reference. In this convention, potential scattering shifts the empty and doubly occupied configurations by $-W_f$ and $+W_f$, respectively, and vanishes in the singly occupied sector. We will adopt this convention in the main text.

\subsection{Scalar anomalous scattering: local pairing renormalization}
Within the strictly flat band, we have
\begin{equation}
	Z_{\mathbf{k} \mathbf{k}'}^{+}=V_{\mathbf{k}'}^{*}V_{\mathbf{k}}\frac{\Delta}{\Delta^{2}-E_2^{2}}, \quad 	Z_{\mathbf{k} \mathbf{k}'}^{-}=V_{\mathbf{k}'}^{*}V_{\mathbf{k}}\frac{\Delta}{\Delta^{2}-E_0^{2}}.
\end{equation}
The corresponding scalar combination reads
\begin{equation}
	Z_{\mathbf{k} \mathbf{k}'}=  \frac{1}{4} (Z_{\mathbf{k} \mathbf{k}'}^{+} + Z_{\mathbf{k} \mathbf{k}'}^{-})= - \frac{1}{4} V_{\mathbf{k}'}^{*}V_{\mathbf{k}}\Delta \left(\frac{1}{E_{0}^{2}-\Delta^{2}}+\frac{1}{E_{2}^{2}-\Delta^{2}}\right),
\end{equation}
and we can write the scalar anomalous scattering part as 
\begin{equation}
	\begin{aligned}
		\mathcal{H}_{\mathrm{anom}} &= - \frac{\mathcal{V}^2 \Delta}{2}\left(\frac{1}{E_{0}^{2}-\Delta^{2}} + \frac{1}{E_{2}^{2}-\Delta^{2}}\right)  \left[  \Big( \frac{1}{\mathcal{V}}\sum_{\mathbf{k}'}V_{\mathbf{k}'}^{*} \gamma_{\mathbf{k}'\uparrow}^{\dagger} \Big) \Big(\frac{1}{\mathcal{V}}\sum_{\mathbf{k}}V_{\mathbf{k}} \gamma_{-\mathbf{k} \downarrow}^{\dagger}\Big) + \mathrm{h.c.} \right]\\
		&=Z_{f}\,f_{\uparrow}^{\dagger}f_{\downarrow}^{\dagger}+\mathrm{h.c.}\,
	\end{aligned}
\end{equation}
\end{widetext}
where we have used the fact $V_{\mathbf{k}} = V_{-\mathbf{k}}^{*}$ (we assume the hybridization satisfies time‑reversal symmetry) and $Z_f$ is defined by  $Z_f = - \frac{\mathcal{V}^2 \Delta}{2}  \left( \frac{1}{E_{0}^{2}-\Delta^{2}} + \frac{1}{E_{2}^{2}-\Delta^{2}} \right)$. Physically, $Z_f$  is a local anomalous‑scattering amplitude, and it should not be interpreted as a uniform renormalization of the bulk superconducting order parameter by a single impurity. In the limit $|\Delta|\ll E_{0,2}$, we have $Z_{f}\simeq -\frac{\mathcal{V}^{2}\Delta}{2}\left(\frac{1}{E_{0}^{2}}+\frac{1}{E_{2}^{2}}\right)$.

\subsection{Triplet anomalous exchange }
In general multiband models, $ T_{\mathbf{k}n \mathbf{k}'n'}=Z_{\mathbf{k}n \mathbf{k}'n'}^{+}-Z_{\mathbf{k}n \mathbf{k}'n'}^{-}$ is non‑vanishing. It couples to the impurity spin and generates equal‑spin Cooper pairs. However, for the strictly flat target band, we can simply have
\begin{equation}
	T_{\mathbf{k}\mathbf{k}'}=V_{\mathbf{k}'}^{*}V_{\mathbf{k}}\Delta \left( \frac{1}{E_{0}^{2}-\Delta^{2}}-\frac{1}{E_{2}^{2}-\Delta^{2}} \right),
\end{equation}
which is fully factorized. As  $V_{\mathbf{k}} = V_{-\mathbf{k}}^{*}$ for the hybridization satisfying time‑reversal symmetry,  we can obtain
\begin{equation}
\begin{aligned}
\mathcal{H}_{\mathrm{tri}} = -  \left(\mathbf{S}_{d}\cdot \sum_{\boldsymbol{k}\boldsymbol{k}'} T_{\boldsymbol{k}\boldsymbol{k}'} \boldsymbol{t}_{\boldsymbol{k}\boldsymbol{k}'}^{\dagger} +\mathrm{h.c.} \right)
= T_f \mathbf{S}_{d}\cdot \mathbf{t}_{f} +\mathrm{h.c.},
\end{aligned}
\end{equation}
with $T_f = -  \mathcal{V}^2 \Delta \left( \frac{1}{E_{0}^{2}-\Delta^{2}}-\frac{1}{E_{2}^{2}-\Delta^{2}} \right)$ and $\mathbf{t}_{f} = \frac{1}{2}\sum_{\sigma\sigma'} f_{\sigma}^{\dagger}\left(\boldsymbol{\sigma}\,i\sigma_y\right)_{\sigma\sigma'} f_{\sigma'}^{\dagger}$. 
The three components of the operator $\mathbf{t}_{f}$ are proportional to
\begin{equation}
\begin{aligned}
	x:&\quad -f_{\uparrow}^{\dagger}f_{\uparrow}^{\dagger} + f_{\downarrow}^{\dagger}f_{\downarrow}^{\dagger} = 0,\\
	y:&\quad i\left(f_{\uparrow}^{\dagger}f_{\uparrow}^{\dagger} + f_{\downarrow}^{\dagger}f_{\downarrow}^{\dagger}\right) = 0,\\
	z:&\quad f_{\uparrow}^{\dagger}f_{\downarrow}^{\dagger} + f_{\downarrow}^{\dagger}f_{\uparrow}^{\dagger} = 0,
\end{aligned}
\end{equation}
which indicates all three spin components vanish identically by fermionic antisymmetry. Consequently, under the flat-band and hybridization-symmetry assumptions that reduce both orbital factors to the same active mode, the projected anomalous triplet-exchange term vanishes as an operator identity, $\mathcal{H}_{\mathrm{tri}}=0$, rather than merely having a vanishing expectation value in a particular state.  Furthermore, under impurity particle‑hole symmetry $E_{0}=E_{2}$, the coefficient $T_{\mathbf{k}\mathbf{k}'}$ itself vanishes identically.

\section{Active and dark orbital decomposition}\label{sec:appendix3}
Here, we derive the decomposition of the local electron operator into the impurity-coupled active orbital and its orthogonal dark complement. We consider a single target flat band for each spin and assume spin-independent Bloch wave functions and hybridization amplitudes. The system contains $N$ unit cells with periodic boundary conditions. Let $\gamma_{\mathbf k\sigma}$ annihilate an electron in the target flat band. Its normalized Bloch eigenvector satisfies $\sum_{\alpha}|\chi_{\mathbf k\alpha}|^2=1$, and the band operators obey $\bigl\{\gamma_{\mathbf k\sigma},
	\gamma_{\mathbf k' \sigma'}^\dagger
	\bigr\} = \delta_{\mathbf k\mathbf k'}\delta_{\sigma\sigma'}$.
Thus, the physical local electron operator can be expressed as
\begin{equation}
  c_{i\alpha\sigma}
	=
	\frac{1}{\sqrt N}
	\sum_{\mathbf k}
	e^{i\mathbf k\cdot\mathbf R_i}
	\chi_{\mathbf k\alpha}\gamma_{\mathbf k\sigma},
	\label{eq:app_projected_local_operator}
\end{equation}
where we have only considered the flat-band component, and contributions from the other bands have been ignored.

The hybridization with the target band takes the form
\begin{equation}
	\mathcal H_{\mathrm{hyb}}^{\mathrm{FB}}
	= \sum_{\mathbf k,\sigma} \left( V_{\mathbf k}d_\sigma^\dagger\gamma_{\mathbf k\sigma}
	+\mathrm{h.c.} \right).
\end{equation}
For nonzero projected hybridization, as $\mathcal V = \sqrt{\sum_{\mathbf k}|V_{\mathbf k}|^2}$ and $f_\sigma = \frac{1}{\mathcal V} \sum_{\mathbf k}V_{\mathbf k}\gamma_{\mathbf k\sigma}$, it follows that
\begin{equation}
	\mathcal H_{\mathrm{hyb}}^{\mathrm{FB}}
	= \mathcal V\sum_\sigma
	\left(d_\sigma^\dagger f_\sigma+\mathrm{h.c.}\right),
\end{equation}
which indicates the impurity couples directly to a single normalized combination of the flat-band states.

To complete the orbital basis, we introduce an $N\times N$ unitary matrix $U$ whose first row is
\begin{equation}
	U_{0\mathbf k}=\frac{V_{\mathbf k}}{\mathcal V}.
\end{equation}
The remaining rows define $N-1$ orthonormal dark orbitals,
\begin{equation}
	g_{l\sigma} = \sum_{\mathbf k}U_{l\mathbf k}\gamma_{\mathbf k\sigma}, \qquad l=1,\ldots,N-1.
	\label{eq:app_dark_definition}
\end{equation}
Unitarity gives
\begin{equation}
	\{g_{l\sigma},g_{m\sigma'}^\dagger\}
	= \delta_{lm}\delta_{\sigma\sigma'},
	\qquad
	\{g_{l\sigma},f_{\sigma'}^\dagger\}=0.
\end{equation}
These orbitals are dark in the sense that they have no direct hybridization matrix element with the impurity. Their individual definitions are not unique, since any unitary rotation within the dark subspace yields an equivalent basis.

The inverse transformation is
\begin{equation}
	\gamma_{\mathbf k\sigma}
	= \frac{V_{\mathbf k}^*}{\mathcal V}f_\sigma
	+ \sum_{l=1}^{N-1}U_{l\mathbf k}^*g_{l\sigma}.
	\label{eq:app_inverse_band_transform}
\end{equation}
Substituting Eq.~\eqref{eq:app_inverse_band_transform} into Eq.~\eqref{eq:app_projected_local_operator} yields
\begin{equation}
 c_{i\alpha\sigma}	=
	\Phi_\alpha(\mathbf R_i)f_\sigma
	+ \sum_{l=1}^{N-1}
	\Psi_{l,\alpha}(\mathbf R_i)g_{l\sigma},
	\label{eq:localDecomposition}
\end{equation}
where
\begin{align}
	\Phi_\alpha(\mathbf R_i)
	&=
	\frac{1}{\mathcal V\sqrt N}
	\sum_{\mathbf k}
	e^{i\mathbf k\cdot\mathbf R_i} V_{\mathbf k}^*  \,
	\chi_{\mathbf k\alpha},
	\label{eq:app_active_amplitude}\\
	\Psi_{l,\alpha}(\mathbf R_i)
	&=
	\frac{1}{\sqrt N}
	\sum_{\mathbf k}
	e^{i\mathbf k\cdot\mathbf R_i} U_{l\mathbf k}^* \,
	\chi_{\mathbf k\alpha}.
	\label{eq:app_dark_amplitude}
\end{align}

Using the discrete Fourier orthogonality relation $\frac{1}{N}\sum_ie^{i(\mathbf k-\mathbf q)\cdot\mathbf R_i} 	= \delta_{\mathbf k\mathbf q}$, we obtain
\begin{equation}
	\sum_{i,\alpha}|\Phi_\alpha(\mathbf R_i)|^2 =
	\frac{1}{\mathcal V^2}
	\sum_{\mathbf k}|V_{\mathbf k}|^2
	\sum_\alpha|\chi_{\mathbf k\alpha}|^2 = 1.
	\label{eq:activeNormalization}
\end{equation}
The same calculation establishes the orthogonality relations
\begin{align}
	\sum_{i,\alpha}
	\Phi_\alpha^*(\mathbf R_i)
	\Psi_{l,\alpha}(\mathbf R_i)
	&=0,\\
	\sum_{i,\alpha}
	\Psi_{l,\alpha}^*(\mathbf R_i)
	\Psi_{m,\alpha}(\mathbf R_i)
	&=\delta_{lm}.
\end{align}
Multiplying Eq.~\eqref{eq:localDecomposition} by $\Phi_\alpha^*(\mathbf R_i)$ and summing over all local orbitals therefore gives
\begin{equation}
	f_\sigma
	= \sum_{i,\alpha}
	\Phi_\alpha^*(\mathbf R_i) c_{i\alpha\sigma}.
\end{equation}
Further taking the Hermitian conjugate, we can obtain $	f_\sigma^\dagger =\sum_{i,\alpha} \Phi_\alpha(\mathbf R_i)c_{i\alpha\sigma}^\dagger$, which identifies $\Phi_\alpha(\mathbf R_i)$ as the real-space wave function of the normalized active bath orbital. Its squared modulus $|\Phi_\alpha(\mathbf R_i)|^2$  gives the probability weight of this single-particle orbital on site $(i,\alpha)$.

\section{Derivation of the matrix elements}\label{sec:appendix4}
Based on Eqs.~\eqref{eq:Lehmann} and \eqref{eq:phyElectron}  in the main text, we have
\begin{equation}
\begin{aligned}
|\mathcal{U}_{i\alpha\sigma}^{mG}|^2 &=  |\Phi_\alpha(\mathbf R_i)|^2 | \langle m | f_{\sigma}^{\dagger} | G \rangle|^2, \\
|\mathcal{V}_{i\alpha\sigma}^{mG}|^2 &=  |\Phi_\alpha(\mathbf R_i)|^2 | \langle m | f_{\sigma} | G \rangle|^2,
\end{aligned}
\end{equation}
and 
\begin{equation}
	\begin{aligned}
		A_{i\alpha}(\omega)
		&=  |\Phi_\alpha(\mathbf R_i)|^2 A_f^+ \, \delta(\omega-\Omega_{\mathrm{YSR}})\\
		&\quad+  |\Phi_\alpha(\mathbf R_i)|^2  A_f^- \, \delta(\omega+\Omega_{\mathrm{YSR}}),
	\end{aligned}
\end{equation}
with $A_f^+ =  \sum_{m\sigma} | \langle m | f_{\sigma}^{\dagger} | G \rangle|^2$ and $A_f^- =  \sum_{m\sigma} | \langle m | f_{\sigma} | G \rangle|^2$. Further define $ A_{i\alpha}^{\pm} =  |\Phi_\alpha(\mathbf R_i)|^2 A_f^{\pm}$, we can obtain Eq.~\eqref{eq:YSR_Lehmann} in the main text.

For an unpolarized doublet ground state, the transitions to the singlet state are governed by the following four nonvanishing matrix elements:
\begin{equation}
\begin{aligned}
	\langle S|f_{\uparrow}^{\dagger}|D_{-,\downarrow}\rangle
	&=\frac{u_f}{\sqrt{2}}, \quad \langle S|f_{\uparrow}|D_{-,\uparrow}\rangle
	=\frac{\mathrm{sgn}(\Delta_f)v_f}{\sqrt{2}},\\
   \langle S|f_{\downarrow}^{\dagger}|D_{-,\uparrow}\rangle
   &=-\frac{u_f}{\sqrt{2}}, \quad  \langle S|f_{\downarrow}|D_{-,\downarrow}\rangle
   =\frac{\mathrm{sgn}(\Delta_f)v_f}{\sqrt{2}}.
\end{aligned}
\end{equation}
These matrix elements express the spin selection rules for transitions between the doublet and singlet states. Starting from $|D_{-,\uparrow}\rangle$, the singlet can be reached by adding a spin-down electron or removing a spin-up electron. For $|D_{-,\downarrow}\rangle$, the allowed electron spins are reversed. Electron addition acts on the empty component of the active orbital and therefore carries the coherence amplitude $u_f$, whereas electron removal acts on its doubly occupied component and carries $v_f$. The factor $1/\sqrt{2}$ arises from the overlap of the resulting product spin state with the normalized singlet. All other single-electron matrix elements connecting the lower doublet to this singlet vanish. Finally, we can obtain $A^+_f = u_f^2/2$ and $A^-_f = v_f^2/2$ for the doublet ground state. Note that the spectral weights are averaged over the two degenerate initial states, each occupied with probability $1/2$.

On the other hand, for a singlet ground state, the transitions to the lower doublet are governed by the following four nonvanishing matrix elements:
\begin{equation}
	\begin{aligned}
		\langle D_{-,\uparrow}|f_{\uparrow}^{\dagger}|S\rangle
		&=\frac{\mathrm{sgn}(\Delta_f)v_f}{\sqrt{2}}, \quad 
		\langle D_{-,\downarrow}|f_{\uparrow}|S\rangle
		=\frac{u_f}{\sqrt{2}},\\		
		\langle D_{-,\downarrow}|f_{\downarrow}^{\dagger}|S\rangle
		&=\frac{\mathrm{sgn}(\Delta_f)v_f}{\sqrt{2}}, \quad 
		\langle D_{-,\uparrow}|f_{\downarrow}|S\rangle
		=-\frac{u_f}{\sqrt{2}}.
	\end{aligned}
\end{equation}
In the singlet ground state, the active orbital is singly occupied and its spin forms a singlet with the impurity spin. Electron addition produces a doubly occupied active orbital and therefore probes the component of the final doublet proportional to $v_f$. Conversely, electron removal leaves the active orbital empty and probes the component proportional to $u_f$. Conservation of the total spin projection requires that adding a spin-up (spin-down) electron produces $|D_{-,\uparrow}\rangle$ ($|D_{-,\downarrow}\rangle$), whereas removing a spin-up (spin-down) electron produces $|D_{-,\downarrow}\rangle$ ($|D_{-,\uparrow}\rangle$). Each allowed transition carries a factor of $1/\sqrt{2}$ from the spin structure of the initial singlet. Since the singlet ground state is nondegenerate, no initial-state average is required, and we obtain $A^+_f = v_f^2$ and $A^-_f = u_f^2$.

\section{Quantum-geometric decomposition of the YSR spectral spread}
\label{sec:appendix5}
We now derive the quantum-geometric decomposition of the quadratic spread of the YSR spectral weight. We use the periodic Bloch convention associated with the unit-cell coordinates $\mathbf R_i$.  The quadratic spread is defined by
\begin{align}
	\mathcal{Q}_s
	& = \sum_{i,\alpha} 
	|\mathbf R_i-\bar{\mathbf R}|^2 |\Phi_\alpha(\mathbf R_i)|^2,
	\label{eq:app_spread_definition1}
\end{align}
with $\overline{\mathbf R} =  \sum_{i,\alpha} \mathbf R_i |\Phi_\alpha(\mathbf R_i)|^2$. Thus, $	\mathcal{Q}_s$ measures the spatial extent of the YSR spectral weight about its centroid.

\subsection{Momentum-space representation of the spatial moments}
We first introduce the hybridization-weighted Bloch wave packet
\begin{equation}
	|\psi_{\mathbf k}\rangle
	=
	w_{\mathbf k}|\chi_{\mathbf k}\rangle,
	\qquad
	w_{\mathbf k}
	=
	\frac{\sqrt N\,V_{\mathbf k}^*}{\mathcal V}.
	\label{eq:app_spread_wavepacket}
\end{equation}
The normalized Brillouin-zone average is denoted by
\begin{equation}
	\langle X\rangle_{\mathrm{BZ}}
	=
	\frac{1}{N}\sum_{\mathbf k}X(\mathbf k)
	\ \longrightarrow\
	\frac{1}{\Omega_{\mathrm{BZ}}}
	\int_{\mathrm{BZ}}d^d k\,X(\mathbf k),
	\label{eq:app_spread_bz_average}
\end{equation}
where $\Omega_{\mathrm{BZ}}$ is the Brillouin-zone volume. With this convention, we have
\begin{equation}
	\Phi_\alpha(\mathbf R_i)
	= \left\langle
	e^{i\mathbf k\cdot\mathbf R_i}\psi_{\mathbf k\alpha}
	\right\rangle_{\mathrm{BZ}},
	\qquad
	\left\langle \langle\psi_{\mathbf k}|\psi_{\mathbf k}\rangle
	\right\rangle_{\mathrm{BZ}}	=1.
	\label{eq:app_spread_fourier}
\end{equation}
Unlike $|\chi_{\mathbf k}\rangle$, the wave packet $|\psi_{\mathbf k}\rangle$ is not normalized separately at each momentum. For brevity, we denote $\partial_\mu=\partial/\partial k_\mu$. Using $R_{i\mu}e^{i\mathbf k\cdot\mathbf R_i} =-i\partial_\mu e^{i\mathbf k\cdot\mathbf R_i}$ and integrating by parts gives
\begin{equation}
	R_{i\mu}\Phi_\alpha(\mathbf R_i)
	=
	\left\langle
	e^{i\mathbf k\cdot\mathbf R_i}
	i\partial_\mu\psi_{\mathbf k\alpha}
	\right\rangle_{\mathrm{BZ}}.
	\label{eq:app_spread_position_derivative}
\end{equation}
The boundary contributions cancel between opposite faces of the
Brillouin zone because $\psi_{\mathbf k\alpha}$ is periodic and
$e^{i\mathbf G\cdot\mathbf R_i}=1$ for any reciprocal-lattice
vector $\mathbf G$. Consequently,
\begin{equation}
	(R_{i\mu}-\bar R_\mu)\Phi_\alpha(\mathbf R_i)
	=
	\left\langle
	e^{i\mathbf k\cdot\mathbf R_i}
	(i\partial_\mu-\bar R_\mu)\psi_{\mathbf k\alpha}
	\right\rangle_{\mathrm{BZ}}.
	\label{eq:app_spread_centered_derivative}
\end{equation}

To apply Parseval's identity explicitly, we can define
\begin{align}
	F_{\mu\alpha}(\mathbf R_i)
	&=
	(R_{i\mu}-\bar R_\mu)\Phi_\alpha(\mathbf R_i),\\
	B_{\mu\alpha}(\mathbf k)
	&=
	(i\partial_\mu-\bar R_\mu)\psi_{\mathbf k\alpha}.
\end{align}
Eq.~\eqref{eq:app_spread_centered_derivative} identifies these quantities as a Fourier pair, so that
\begin{equation}
	B_{\mu\alpha}(\mathbf k)
	=
	\sum_i e^{-i\mathbf k\cdot\mathbf R_i}
	F_{\mu\alpha}(\mathbf R_i).
\end{equation}
Using $\langle e^{i\mathbf k\cdot(\mathbf R_i-\mathbf R_j)}
\rangle_{\mathrm{BZ}}=\delta_{ij}$, we obtain
\begin{align}
	\left\langle
	B_{\mu\alpha}^* B_{\nu\alpha}
	\right\rangle_{\mathrm{BZ}}
	&= \sum_{i,j}
	F_{\mu\alpha}^*(\mathbf R_i)
	F_{\nu\alpha}(\mathbf R_j)
	\left\langle
	e^{i\mathbf k\cdot(\mathbf R_i-\mathbf R_j)}
	\right\rangle_{\mathrm{BZ}}
	\nonumber\\
	&= \sum_i
	F_{\mu\alpha}^*(\mathbf R_i)
	F_{\nu\alpha}(\mathbf R_i).
	\label{eq:app_spread_parseval}
\end{align}
Summing over the orbital index therefore gives
\begin{equation}
		\mathcal{Q}_s=	\sum_\mu \left\langle \left\| (i\partial_\mu-\bar R_\mu)|\psi_{\mathbf k}\rangle
	\right\|^2	\right\rangle_{\mathrm{BZ}}.
	\label{eq:app_spread_momentum_scalar}
\end{equation}
The corresponding first-moment identity is
\begin{equation}
	\bar R_\mu
	=	\left\langle
	\langle\psi_{\mathbf k}|
	i\partial_\mu\psi_{\mathbf k}\rangle
	\right\rangle_{\mathrm{BZ}}.
	\label{eq:app_spread_momentum_centroid}
\end{equation}

\subsection{Decomposition into geometric and hybridization contributions}
We parameterize the hybridization weight as
\begin{equation}
	w_{\mathbf k}
	=	\sqrt{\rho_{\mathbf k}}\,e^{i\theta_{\mathbf k}},
	\qquad	\rho_{\mathbf k}
	=	\frac{N|V_{\mathbf k}|^2}{\mathcal V^2},
	\label{eq:app_spread_rho}
\end{equation}
Here, $\theta_{\mathbf k}=\arg V_{\mathbf k}^*$ wherever $V_{\mathbf k}\ne0$, and one can readily verify $\langle\rho_{\mathbf k}\rangle_{\mathrm{BZ}}=1$. Define the 
Berry connection, and quantum metric by
\begin{align}
	\mathcal A_{\mathbf k,\mu}
	&=	i\langle\chi_{\mathbf k}|
	\partial_\mu\chi_{\mathbf k}\rangle,\\
	g_{\mathbf k,\mu \nu}
	&=	\operatorname{Re}
	\langle\partial_\mu\chi_{\mathbf k}|
	(1-\mathcal{P}_{\mathbf k})
	|\partial_\nu\chi_{\mathbf k}\rangle
	\nonumber\\
	&=	\frac12\operatorname{Re}\operatorname{Tr}
	\left[ (\partial_\mu \mathcal{P}_{\mathbf k})
	(\partial_\nu \mathcal{P}_{\mathbf k})
	\right],
\end{align}
where $\operatorname{Tr}(\cdot)$ denotes the trace over the orbital index $\alpha$. We also introduce $b_{\mathbf k,\mu} = \mathcal A_{\mathbf k,\mu} -\partial_\mu\theta_{\mathbf k}$.

The derivative of the normalized Bloch state can be separated into components parallel and orthogonal to the state itself:
\begin{equation}
	|\partial_\mu\chi_{\mathbf k}\rangle
	=	-i  \mathcal A_{\mathbf k,\mu} |\chi_{\mathbf k}\rangle
	+	(1-\mathcal{P}_{\mathbf k})|\partial_\mu\chi_{\mathbf k}\rangle.
	\label{eq:app_spread_parallel_perpendicular}
\end{equation}
Substituting this decomposition into the derivative of
$|\psi_{\mathbf k}\rangle =\sqrt{\rho_{\mathbf k}}e^{i\theta_{\mathbf k}} |\chi_{\mathbf k}\rangle$ gives
\begin{align}
	&(i\partial_\mu-\bar R_\mu)|\psi_{\mathbf k}\rangle
	\nonumber\\
	&=
	e^{i\theta_{\mathbf k}}
	\Big[	\big(	i\partial_\mu\sqrt{\rho_{\mathbf k}}
	+	\sqrt{\rho_{\mathbf k}}(b_{\mathbf k, \mu}-\bar R_\mu)
	\big)|\chi_{\mathbf k}\rangle
	\nonumber\\
	& \quad +	i\sqrt{\rho_{\mathbf k}}
	(1-\mathcal{P}_{\mathbf k})
	|\partial_\mu\chi_{\mathbf k}\rangle
	\Big].
	\label{eq:app_spread_derivative_decomposition}
\end{align}
The two terms in this expression are orthogonal in orbital space. Moreover, $\partial_\mu\sqrt{\rho_{\mathbf k}}$ and $\sqrt{\rho_{\mathbf k}}(b_\mu-\bar R_\mu)$ are real.
Taking the real part of the inner product for two spatial directions therefore yields
\begin{align}
	&\operatorname{Re}
	\left\{
	\left[
	(i\partial_\mu-\bar R_\mu)|\psi_{\mathbf k}\rangle
	\right]^\dagger
	\left[
	(i\partial_\nu-\bar R_\nu)|\psi_{\mathbf k}\rangle
	\right]
	\right\}
	\nonumber\\
	&\quad=
	\rho_{\mathbf k} g_{\mathbf k,\mu \nu}
	+ (\partial_\mu\sqrt{\rho_{\mathbf k}})
	(\partial_\nu\sqrt{\rho_{\mathbf k}})
	\nonumber\\
	&\qquad+
	\rho_{\mathbf k}
	(b_	{\mathbf k,\mu}-\bar R_\mu)(b_	{\mathbf k,\nu}-\bar R_\nu).
	\label{eq:app_spread_pointwise_identity}
\end{align}

The centroid can also be expressed in terms of the dressed connection. Direct evaluation gives
\begin{equation}
	\langle\psi_{\mathbf k}|
	i\partial_\mu\psi_{\mathbf k}\rangle
	=	\rho_{\mathbf k} b_{\mathbf k,\mu}
	+	\frac{i}{2}\partial_\mu\rho_{\mathbf k}.
\end{equation}
The Brillouin-zone average of the total derivative vanishes by periodicity. Eq.~\eqref{eq:app_spread_momentum_centroid} therefore becomes
\begin{equation}
	\bar R_\mu
	=	\langle \rho_{\mathbf k} b_{\mathbf k,\mu} \rangle_{\mathrm{BZ}}.
	\label{eq:app_spread_centroid_connection}
\end{equation}

According to Eq.~\eqref{eq:app_spread_pointwise_identity}, we can obtain the quadratic-spread decomposition as
\begin{align}
	\mathcal{Q}_s&=
	\langle \rho_{\mathbf k}\,\operatorname{tr}g_{\mathbf k}\rangle_{\mathrm{BZ}}
	+	\left\langle
	|\nabla_{\mathbf k}\sqrt{\rho_{\mathbf k}}|^2
	\right\rangle_{\mathrm{BZ}}
	\nonumber\\ 	
	&\quad+\left\langle \rho_{\mathbf k} |{\mathbf b}_{\mathbf k} -\bar{\mathbf R}|^2
	\right\rangle_{\mathrm{BZ}},
	\label{eq:spread_geometric}
\end{align}
where $\operatorname{tr}g_{\mathbf k}=\sum_\mu g_{\mathbf k, \mu\mu}$.The second and third terms are nonnegative, implying
\begin{equation}
	\mathcal{Q}_s
	\ge \langle \rho_{\mathbf k} \operatorname{tr} g_{\mathbf k} \rangle_{\mathrm{BZ}}.
\end{equation}
This bound involves the hybridization-weighted quantum metric, rather than its unweighted Brillouin-zone average.

\subsection{Gauge invariance and physical interpretation}
Under a Bloch-gauge transformation $|\chi_{\mathbf k}\rangle\to e^{i\zeta_{\mathbf k}}|\chi_{\mathbf k}\rangle$, the projected hybridization transforms as
$V_{\mathbf k}\to e^{i\zeta_{\mathbf k}}V_{\mathbf k}$. Consequently, we have
\begin{equation}
	\theta_{\mathbf k}\to\theta_{\mathbf k}-\zeta_{\mathbf k},
	\qquad
	\mathcal A_\mu\to\mathcal A_\mu-\partial_\mu\zeta_{\mathbf k},
\end{equation}
so that $|\psi_{\mathbf k}\rangle$, $\rho_{\mathbf k}$, and $b_\mu$ remain invariant. Each contribution in Eq.~\eqref{eq:spread_geometric} is therefore invariant
under this gauge transformation. If the projected hybridization has nodes, its phase and the dressed connection are defined patchwise away from the nodal set, and the decomposition is understood through the corresponding integrable limits. Eq.~\eqref{eq:app_spread_momentum_scalar}, which does not require an amplitude-phase decomposition, remains the primary expression for the spread.

The three terms in Eq.~\eqref{eq:spread_geometric} describe the contributions from the Bloch-state quantum metric, the momentum dependence of the hybridization amplitude, and the covariance of the dressed connection, respectively. The same wave-packet decomposition appears in the flat-band Kondo-cloud problem~\cite{YangLaw2026}. In the present setting, its application to YSR spectroscopy follows from the factorization of the local pole residues: the normalized
single-electron transition profile coincides with the probability distribution of the active bath orbital. Thus, the spread depends jointly on the bath-band geometry and the impurity hybridization profile.

All spatial moments above refer to unit-cell coordinates. For moments defined using the physical orbital positions, $\mathbf R_i$ must be replaced by $\mathbf R_i+\boldsymbol\tau_\alpha$, where $\boldsymbol\tau_\alpha$ is the intracell orbital position. The momentum-space derivatives and geometric quantities should be modified consistently to include this orbital embedding.

\bibliography{Ref.bib}

\end{document}